\documentclass[reprint, amsmath,amssymb,nofootinbib,floatfix, aps, longbibliography]{revtex4-1}
\usepackage{graphicx}
\usepackage{dcolumn}
\usepackage{bm}
\usepackage[colorlinks=true,urlcolor=rossos,anchorcolor=black,citecolor=mygreen,filecolor=black,linkcolor=black,menucolor=blue,linktocpage=true]{hyperref} 
\usepackage{booktabs}
\usepackage{colortbl}
\usepackage{collcell}
\usepackage{enumerate}
\usepackage{float}
\usepackage{verbatim}
\usepackage{multirow}
\usepackage{xparse}
\usepackage{slashed}
\usepackage{booktabs}
\usepackage[table]{xcolor}

\usepackage[utf8]{inputenc}
\usepackage{newunicodechar}
\newunicodechar{ }{\,}

\definecolor{rossos}{cmyk}{0,1,1,0.55}
\definecolor{mygreen}{rgb}{0.27, 0.64, 0.48}
\definecolor{mygray}{gray}{.95}

\def\min{\text{min}}
\def\max{\text{max}}

\def\BH{\text{BH}}

\begin{document}

\title{Probing Blazar-Boosted Dark Matter with Paleodetectors}

\author{Fei-Fei Li}
\affiliation{School of Physics, University of Electronic Science and Technology of China, Chengdu 611731, China}

\author{Jin-Wei Wang}
\email{jinwei.wang@uestc.edu.cn}
\affiliation{School of Physics, University of Electronic Science and Technology of China, Chengdu 611731, China}

\begin{abstract}
We investigate the sensitivity of paleodetectors to
blazar-boosted dark matter (BBDM) for scalar, vector,
pseudoscalar, and axial-vector interactions.
Taking BL Lacertae and TXS 0506+056 as representative
sources, we calculate the BBDM fluxes by incorporating
both elastic and deep-inelastic scattering, as well
as the effects of dark matter annihilation on
the central density spikes.
Using olivine as the target material, we construct
the BBDM-induced track-length spectra through Monte
Carlo simulations and assess the impact of electronic
stopping on the track-length spectra.
Due to the high kinetic energies, BBDM particles
can generate long tracks in regions where background
contributions are strongly suppressed.
Benefiting from this feature and their large exposures, paleodetectors can improve the sensitivity to the DM--proton scattering cross section by one to five orders of magnitude relative to the limits derived from PandaX-4T data. Our results highlight the potential of paleodetectors as a complementary probe of light dark matter.
\end{abstract}

\maketitle

\section{Introduction}
\label{sec:intro}
A wide range of astrophysical and cosmological
observations provides compelling evidence for the
existence of dark matter (DM), which accounts for
approximately 85\% of the matter content of the
Universe~\cite{Bertone:2016nfn,hep-ph/0404175,Arbey:2021gdg,Taoso:2007qk,1807.06209}. Despite this compelling evidence, the particle nature of DM and its interactions with Standard Model (SM) particles remain largely unknown. Direct-detection experiments aim to probe these interactions by searching for nuclear recoils induced by DM particles in the Galactic halo. In particular, liquid-xenon experiments such as PandaX-4T~\cite{PandaX:2018wtu,PandaX-4T:2021bab}, LUX-ZEPLIN (LZ)~\cite{LZ:2015kxe,LZ:2018qzl,LZ:2022lsv}, and XENONnT~\cite{XENON:2022ltv,XENON:2023cxc} have placed stringent constraints on weakly interacting massive particles (WIMPs) in the GeV--TeV mass range. However, owing to the low velocities of Galactic halo DM, the energy transferred to target nuclei by sub-GeV DM particles is generally too small to produce observable signals in conventional nuclear-recoil searches.

This kinematic limitation can be overcome if a fraction of the DM population is accelerated to sufficiently high energies through scattering with energetic SM particles. A particularly promising mechanism, proposed in Refs.~\cite{Wang_2022,Granelli:2022ysi}, involves the scattering of DM particles with relativistic particles in blazar jets, giving rise to a population of blazar-boosted dark matter (BBDM). Blazars are a subclass of active galactic nuclei (AGNs) whose relativistic jets are oriented close
to the observer's line of sight (LOS)~\cite{Urry_1995}. In addition, the adiabatic growth of the supermassive black hole (SMBH) at the center of a blazar may lead to the formation of a dense DM spike~\cite{Gondolo_1999}. 
The combination of powerful relativistic jets and dense DM spikes makes blazars potentially efficient accelerators of DM. 
Under favorable astrophysical conditions, the
resulting BBDM flux can exceed that of
cosmic-ray-boosted dark matter (CRDM)~\cite{Bringmann:2018cvk}
by several orders of magnitude and extend to
considerably higher energies, opening up new
opportunities for probing light DM.
 
An alternative approach to DM direct detection
is to search for persistent nuclear-recoil damage
tracks in ancient minerals, commonly referred to
as paleodetectors. Early explorations of this approach date back to the search for WIMP-induced recoil tracks in muscovite mica by Snowden-Ifft
\textit{et al.}~\cite{Snowden-Ifft:1995zgn}. When a DM particle scatters off a nucleus in a mineral, the recoiling nucleus, referred to as a primary knock-on atom (PKA)~\cite{Fung:2025cub}, loses energy as it propagates through the crystal lattice, producing atomic displacements that can
leave a persistent damage track. Under suitable geological conditions, such tracks
can be preserved over timescales of up to
$\mathcal{O}(1)~{\rm Gyr}$ and subsequently
identified using advanced readout techniques.
For example, a mineral sample of only $100~\mathrm{g}$ with an age of $1~\mathrm{Gyr}$ corresponds to an exposure of $10^5~\mathrm{t\,yr}$, far exceeding those achievable in current direct-detection experiments.
Such large exposures make paleodetectors a complementary approach to searches for feebly interacting particles, including DM \cite{Snowden-Ifft:1995zgn,Baum:2018tfw,Drukier:2018pdy,Edwards:2018hcf,Baum:2021jak,Baum:2021chx,Bramante:2021dyx,Baum:2023cct,Fung:2025cub,Wang:2026fmv,Chu:2026skp,Elykov:2026ojl} and neutrinos \cite{Baum:2019fqm,Jordan:2020gxx,Tapia-Arellano:2021cml,Baum:2022wfc,Baum:2023cct}.

In this work, we perform a systematic study of the sensitivity of paleodetectors to BBDM. The combination of BBDM and paleodetectors is
particularly attractive for probing light DM.
The enhanced BBDM flux, together with the large
exposures achievable with paleodetectors, allows
for the accumulation of a substantial number of
signal events even for tiny interaction cross
sections.
More importantly, the energetic nuclear recoils induced by BBDM can produce long damage tracks that extend into regions where the dominant backgrounds are strongly suppressed. Taking BL Lacertae and TXS~0506+056 as representative BBDM sources, we consider four types of DM--quark interactions mediated by scalar, vector, pseudoscalar, and axial-vector particles. We calculate the BBDM-induced nuclear-recoil spectra in olivine and obtain the corresponding track-length spectra through Monte Carlo (MC) simulations using the \texttt{TRIM} code~\cite{Ziegler2010SRIM}. For the benchmark scenarios considered here,
we find that the projected sensitivities of
paleodetectors can improve upon the corresponding
BBDM constraints derived from PandaX-4T data
by approximately one to five orders of magnitude,
depending on the DM mass, mediator mass, and
underlying interaction.

The remainder of this work is organized as follows. In Sec.~\ref{sec:interaction}, we introduce the DM interaction models and derive the cross sections for elastic and deep-inelastic DM--proton scattering. In Sec.~\ref{sec:BBDMflux}, we calculate the BBDM fluxes,
accounting for the astrophysical properties of
the sources and the effects of DM annihilation
on the density spikes. In Sec.~\ref{sec:BBDMtrack}, we calculate the BBDM-induced nuclear-recoil and track-length spectra in olivine, discuss the relevant backgrounds, and
investigate the impact of electronic
stopping (ES) on the observable
track-length distributions. In Sec.~\ref{sec:paleo_cons}, we present the projected sensitivities
of paleodetectors and compare them with the
corresponding constraints derived from PandaX-4T
data. Finally, we conclude in Sec.~\ref{sec:conclusion}.

\section{Dark Matter--Proton Interactions}
\label{sec:interaction}
The interactions between DM and SM particles play a central role in both the production and detection of BBDM. In the production process, DM particles acquire kinetic energy through scattering with relativistic protons in the blazar jet. The same interactions subsequently give rise to nuclear recoils when BBDM particles scatter off the nuclei in the detector. The predicted signal therefore depends on both the strength and the Lorentz structure of the underlying DM--proton interactions. Given the high energies attainable by protons in blazar jets, the momentum transfer in DM--proton scattering can span a broad range. To reliably describe BBDM production over this
broad kinematic range, we consider both elastic
scattering and deep-inelastic scattering (DIS)
for each interaction model.

\subsection{Interaction models}

In this work, we consider a Dirac fermion DM particle $\chi$ with mass $m_\chi$, interacting with SM quarks through the exchange of a massive spin-0 or spin-1 mediator. To investigate the dependence of BBDM production and detection on the underlying interaction, we consider four representative scenarios involving scalar, vector, pseudoscalar, and axial-vector mediators, denoted by $\phi$, $V_\mu$, $a$, and $A_\mu$, respectively. The corresponding Lagrangians are given by
\begin{align}
    \mathcal{L}_S &= \bar{\chi}\left(i \slashed{\partial}- m_\chi\right)\chi  + \frac{1}{2} \partial_\mu \phi \partial^\mu \phi - \frac{1}{2} m_\phi^2 \phi^2 \nonumber\\
    & \quad - g_{S\chi} \bar{\chi} \chi \phi - \sum_q g_{Sq} \bar{q} q \phi,
\end{align}
\begin{align}
   \mathcal{L}_V &= \bar{\chi}\left(i\slashed{\partial} - m_\chi\right)\chi -\frac{1}{4}V_{\mu\nu}V^{\mu\nu} + \frac{1}{2} m_V^2 V_\mu V^\mu   \nonumber\\
   &\quad  - g_{V\chi} \bar{\chi}\gamma^\mu \chi V_\mu - \sum_q g_{Vq} \bar{q}\gamma^\mu q V_\mu ,
\end{align}
\begin{align}
\mathcal{L}_P &= \bar{\chi}\left(i\slashed{\partial} - m_\chi\right)\chi + \frac{1}{2} \partial_\mu a \partial^\mu a- \frac{1}{2} m_a^2 a^2\nonumber\\
&\quad - g_{P\chi} \bar{\chi} i \gamma^5 \chi a - \sum_q g_{Pq} \bar{q} i\gamma^5 q a ,
\end{align}
\begin{align}
\mathcal{L}_A &= \bar{\chi}\left(i\slashed{\partial} - m_\chi\right)\chi -\frac{1}{4}A_{\mu\nu}A^{\mu\nu}+ \frac{1}{2} m_A^2 A_\mu A^\mu \nonumber\\
&\quad - g_{A\chi} \bar{\chi}\gamma^\mu \gamma^5 \chi A_\mu - \sum_{q} g_{Aq} \bar{q}\gamma^\mu\gamma^5 q A_\mu.
\end{align}
Here, $m_\phi$, $m_V$, $m_a$, and $m_A$ denote the masses of the corresponding mediators, while $g_{i\chi}$ and $g_{iq}$, with $i=S,V,P,A$, denote the mediator couplings to DM and SM quarks, respectively. The field-strength tensors of the spin-1 mediators are defined as $V_{\mu\nu}=\partial_\mu V_\nu-\partial_\nu V_\mu$ and $A_{\mu\nu}=\partial_\mu A_\nu-\partial_\nu A_\mu$. For simplicity, we assume flavor-universal couplings to SM quarks.

These four interaction scenarios exhibit distinct momentum and spin dependences, which can lead to considerably different energy spectra of BBDM and the resulting nuclear recoils. In the nonrelativistic limit, scalar and vector interactions predominantly give rise to spin-independent (SI) scattering, whereas pseudoscalar and axial-vector interactions predominantly lead to spin-dependent (SD) scattering. In particular, the pseudoscalar interaction is strongly suppressed at small momentum transfers, making its phenomenology especially sensitive to the high-energy nature of BBDM.

\subsection{Elastic scattering}
\label{sec:elatic}
We first consider elastic scattering between DM and proton. 
Working in the DM rest frame, we denote the total and kinetic energies of the incident
proton by $E_p$ and $T_p=E_p-m_p$, respectively, where
$m_p$ is the proton mass. The proton velocity is given by $\beta=|\mathbf{p}_p|/E_p$, with $\mathbf{p}_p$ being
its three-momentum. The kinetic energy transferred to
the DM particle is denoted by
$T_\chi$, and the squared four-momentum transfer is
defined as $Q^2\equiv-q^2=2m_\chi T_\chi$.

To calculate the elastic scattering cross sections, the
DM--quark interactions introduced above need to be
matched onto the corresponding DM--proton interactions.
The resulting effective proton couplings determine the
normalization of the cross sections, while the
momentum-dependent hadronic form factors account for
the finite size and internal structure of the proton.

\textit{\textbf{Scalar interaction.}---}
For the scalar-mediator scenario, the differential
cross section with respect to the kinetic energy
transferred to DM is given by
\begin{align}
&\frac{d\sigma^{\text{EL},S}_{\chi p}}{dT_\chi}=
\frac{g_{Sp}^2 g_{S\chi}^2 m_\chi}
{32\pi \beta^2 \left(Q^2+m_\phi^2\right)^2}\nonumber\\
&\times \Biggl(
\frac{16m_p^2}{E_p^2}+\frac{4m_p^2Q^2}{E_p^2 m_\chi^2}
+\frac{4Q^2}{E_p^2} + \frac{Q^4}{E_p^2 m_\chi^2}
\Biggl)\widehat{G}_S^2(Q^2),
\label{eq:dsigma_dTchi}
\end{align}
where $g_{Sp}\simeq16g_{Sq}$ is the effective
scalar coupling of the mediator to the proton \cite{Hoferichter:2023ptl,ParticleDataGroup:2024cfk}. The normalized scalar form factor
$\widehat{G}_S(Q^2)$ describes the momentum dependence
of the scalar quark matrix element within the proton.
We adopt the dipole parametrization \cite{Dong:1995ec}
\begin{equation}
\widehat{G}_S(Q^2)
=
\left(1+\frac{Q^2}{\Lambda_p^2}\right)^{-2},
\label{eq:scalar_form_factor}
\end{equation}
where $\Lambda_p=0.8~\mathrm{GeV}$ characterizes the
momentum scale at which the finite-size effects of
the proton become important \cite{Gao:2021sml}.
The normalization $\widehat{G}_S(0)=1$ ensures that
the hadronic matrix element reduces to its
zero-momentum-transfer value in the limit $Q^2\to0$.

\textit{\textbf{Vector interaction.}---}
Unlike the scalar current, the vector current of
the proton involves two independent Lorentz structures,
which are conventionally parametrized by the Dirac
and Pauli form factors. The differential cross section
for the vector-mediator scenario reads
\begin{align}
&\frac{d\sigma^{\text{EL},V}_{\chi p}}{dT_\chi}=
\frac{g_{Vp}^2 g_{V\chi}^2 m_\chi}
{2\pi \beta^2 \left(Q^2+m_V^2\right)^2}\nonumber\\
&\times \Biggl[\left(
1+\frac{T_\chi^2}{2E_p^2}
-\frac{2E_p m_\chi T_\chi
+m_p^2 T_\chi
+m_\chi^2 T_\chi
}{2m_\chi E_p^2}\right)
\widehat{F}_1^2(Q^2)\nonumber\\
&\quad +\frac{T_\chi^2-m_\chi T_\chi}{E_p^2}
\widehat{F}_1(Q^2)\widehat{F}_2(Q^2)
\nonumber\\
&\quad +\left(
\frac{m_\chi T_\chi}{2m_p^2}
-\frac{m_\chi T_\chi}{2E_p^2}
+\frac{T_\chi^2}{4E_p^2}
-\frac{m_\chi T_\chi^2}{2E_p m_p^2}
\right)\widehat{F}_2^2(Q^2)\Biggl],
\label{eq:dsigma_dTchi}
\end{align}
where $g_{Vp}=3g_{Vq}$ is the effective vector
coupling of the mediator to the proton.
The Dirac and Pauli form factors,
$\widehat{F}_1(Q^2)$ and $\widehat{F}_2(Q^2)$,
are parametrized as
\begin{align}
\widehat{F}_1(Q^2)
&=
\left(1+\frac{Q^2}{\Lambda_p^2}\right)^{-2}
\frac{1+0.88\tau}{1+\tau},
\label{eq:vector_form_factor_1}
\\
\widehat{F}_2(Q^2)
&=
-\left(1+\frac{Q^2}{\Lambda_p^2}\right)^{-2}
\frac{0.12}{1+\tau},
\label{eq:vector_form_factor_2}
\end{align}
where $\tau=Q^2/(4m_p^2)$.

\textit{\textbf{Pseudoscalar interaction.}---}
The pseudoscalar interaction differs from the scalar
and vector interactions in its strong dependence on
the momentum transfer. In particular, the elastic
scattering cross section is suppressed by $Q^4$ at
small momentum transfers for a finite mediator mass.
Such a suppression can substantially weaken the
sensitivity of conventional searches for
nonrelativistic halo DM, but becomes less restrictive
when sufficiently large momentum transfers are
kinematically accessible.
The differential cross section for the
pseudoscalar-mediator scenario is given by
\begin{equation}
\frac{d\sigma_{\chi p}^{\mathrm{EL},P}}{dT_\chi}
=
\frac{g_{Pp}^2g_{P\chi}^2m_\chi}
{32\pi\beta^2(Q^2+m_a^2)^2}
\frac{Q^4}{E_p^2m_\chi^2}
\widehat{G}_5^2(Q^2),
\label{eq:elastic_pseudoscalar}
\end{equation}
where the effective pseudoscalar coupling to the
proton is expressed as
$g_{Pp}=m_pg_{Pq}g_A^{u+d}/\widehat{m}$,
with $\widehat{m}=(m_u+m_d)/2\simeq3.45~\mathrm{MeV}$
and $g_A^{u+d}=0.44$ \cite{Hoferichter:2023ptl,ParticleDataGroup:2024cfk}.
The corresponding normalized pseudoscalar
form factor is given by \cite{Dong:1995ec}
\begin{equation}
\widehat{G}_5(Q^2)
=
\frac{1}{(1+Q^2/M_A^2)^2}
\left(
1-\frac{Q^2}{4m_p^2}
\frac{C_{u+d}}{Q^2+M_{u+d}^2}
\right),
\label{eq:pseudoscalar_form_factor}
\end{equation}
where $M_A=1.2~\mathrm{GeV}$,
$C_{u+d}=0.9~\mathrm{GeV}^2$, and
$M_{u+d}=0.33~\mathrm{GeV}$.
Here, $M_A$ is the axial mass scale entering the
hadronic form factors and should not be confused
with the axial-vector mediator mass $m_A$.

\textit{\textbf{Axial-vector interaction.}---}
The proton axial current contains both axial
and induced-pseudoscalar contributions.
A complete description of the corresponding
hadronic matrix element therefore requires
two independent form factors. The differential cross section is given by
\begin{align}
&\frac{d\sigma^{\text{EL},A}_{\chi p}}{dT_\chi}=
\frac{g_{Ap}^2g_{A\chi}^2m_\chi}
{2\pi\left(Q^2+m_A^2\right)^2\beta^2}
\times
\Biggl\{
\Biggl(
1
+\frac{2m_p^2}{E_p^2}
-\frac{T_\chi}{E_p}
 +\frac{m_\chi T_\chi}{2E_p^2}
\nonumber\\
&+\frac{m_p^2T_\chi}{2E_p^2m_\chi}+\frac{4m_p^2m_\chi T_\chi}{E_p^2m_A^2}
+\frac{T_\chi^2}{2E_p^2}
+\frac{4m_p^2m_\chi^2T_\chi^2}
{E_p^2m_A^4}
\Biggr)
\widehat{G}_A^2(Q^2)
\nonumber\\
&-\left(
\frac{m_\chi T_\chi}{E_p^2}
+\frac{4m_\chi^2T_\chi^2}{E_p^2m_A^2}
+\frac{4m_\chi^3T_\chi^3}
{E_p^2m_A^4}
\right)
\widehat{G}_A(Q^2)\widehat{G}_P(Q^2)
\nonumber\\
&+\left(
\frac{m_\chi^2T_\chi^2}
{4E_p^2m_p^2}
+\frac{m_\chi^3T_\chi^3}
{E_p^2m_p^2m_A^2}
+\frac{m_\chi^4T_\chi^4}
{E_p^2m_p^2m_A^4}
\right)
\widehat{G}_P^2(Q^2)
\Biggr\},
\label{eq:dsigma_axial}
\end{align}
where $g_{Ap}=g_A^{u+d}g_{Aq}$ is the effective
axial-vector coupling to the proton, with
$g_A^{u+d}=0.44$ \cite{Alexandrou:2021wzv,Alexandrou:2023qbg}.
The axial and induced-pseudoscalar form factors,
$\widehat{G}_A(Q^2)$ and $\widehat{G}_P(Q^2)$,
are parametrized as
\begin{align}
\widehat{G}_A(Q^2)
&=
\frac{1}{(1+Q^2/M_A^2)^2},
\label{eq:axial_form_factor}
\\
\widehat{G}_P(Q^2)
&=
\frac{1}{(1+Q^2/M_A^2)^2}
\frac{C_{u+d}}{Q^2+M_{u+d}^2},
\label{eq:induced_pseudoscalar_form_factor}
\end{align}
where the values of $M_A$, $C_{u+d}$, and
$M_{u+d}$ are the same as those adopted in
Eq.~\eqref{eq:pseudoscalar_form_factor}. The axial-vector scattering cross section
contains additional mediator-mass-dependent
contributions arising from the longitudinal
component of the massive spin-1 propagator.

\subsection{Deep-inelastic scattering}
The elastic scattering processes discussed above
describe interactions in which the proton remains
intact. However, owing to the high energies attainable by protons in blazar jets, DM--proton scattering can
involve momentum transfers large enough to resolve
the partonic structure of the proton. In this regime, DIS can provide an important
contribution to BBDM production, particularly
at high energies where elastic scattering is
suppressed by the hadronic form factors.

The DIS cross sections are conveniently expressed
in terms of Bjorken scaling variables $x$ and $y$ in the proton rest frame \cite{Buckley:2014ana,AbdulKhalek:2022fyi}. In this frame, the total energy of the incident
DM particle is denoted by $E_\chi$.
It is related to the total energy $E_p$ of the
incident proton in the initial DM rest frame
through
\begin{equation}
E_p=\frac{m_p E_\chi}{m_\chi}.
\end{equation}
Following the treatments in Refs. \cite{ParticleDataGroup:2024cfk,Berger:2018urf,Su:2023zgr,Wang:2025ztb,DeMarchi:2025uoo}, 
we obtain the following double-differential
cross sections for the four interaction scenarios.

For the scalar interaction, the cross section is
given by
\begin{equation}
\begin{split}
\frac{d^2\sigma_{\rm DIS}^S}{dxdy} &=
\frac{g_{S\chi}^2 g_{Sq}^2}{4\pi(Q^2+m_\phi^2)^2}
\frac{E_\chi^3 m_p}{E_\chi^2-m_\chi^2}F(x, Q^2) \\
&\quad\times\left(\frac{y^2}{2}  +\frac{m_\chi^2}{E_\chi m_p} \frac{y}{x}\right).
\end{split}
\end{equation}
For the vector interaction, we have
\begin{equation}
\begin{split}
\frac{d^2\sigma_{\rm DIS}^V}{dxdy} &=
\frac{g_{V\chi}^2 g_{Vq}^2}{4\pi(Q^2+m_V^2)^2}
\frac{E_\chi^3 m_p}{E_\chi^2-m_\chi^2}F(x, Q^2) \\
&\quad\times\left(2-2y + y^2  -\frac{m_\chi^2}{E_\chi m_p} \frac{y}{x}\right).
\end{split}
\end{equation}
Similarly, the cross section for the pseudoscalar
interaction is given by
\begin{equation}
\begin{split}
\frac{d^2\sigma_{\rm DIS}^P}{dxdy} =
\frac{g_{P\chi}^2 g_{Pq}^2}{4\pi(Q^2+m_a^2)^2}
\frac{E_\chi^3 m_p}{E_\chi^2-m_\chi^2}F(x, Q^2) \times \frac{y^2}{2}.
\end{split}
\end{equation}
Finally, for the axial-vector interaction,
the cross section reads
\begin{equation}
\begin{split}
\frac{d^2\sigma_{\rm DIS}^A}{dxdy} &=
\frac{g_{A\chi}^2 g_{Aq}^2}{4\pi(Q^2+m_A^2)^2}
\frac{E_\chi^3 m_p}{E_\chi^2-m_\chi^2} F(x, Q^2) \\
&\quad\times\left(2-2y + y^2  +\frac{m_\chi^2}{E_\chi m_p} \frac{y}{x}\right).
\end{split}
\end{equation}
Here, owing to the assumption of flavor-universal
mediator couplings to SM quarks, the dependence on
the partonic content of the proton can be collected
into a common function,
\begin{equation}
F(x,Q^2)
=
\sum_{f=u,d,s,c,b}
x\left[f(x,Q^2)+\bar{f}(x,Q^2)\right],
\label{eq:dis_structure_function}
\end{equation}
where $f(x,Q^2)$ and $\bar{f}(x,Q^2)$ are the parton distribution functions (PDFs)
of quarks and antiquarks of flavor $f$, respectively.
Throughout this work, we employ the MSTW 2008 next-to-next-to-leading order PDFs \cite{Martin:2009iq}. 

For the calculation of the BBDM flux, however,
it is more convenient to express the DIS cross
sections in terms of the outgoing DM particle's kinetic energy $T_\chi$ and the cosine of the 
scattering angle $\mu_s$ in the initial DM rest frame, which is given by 
\begin{equation}
\frac{d^2\sigma^{\rm DIS}_{\chi p}}{dT_\chi d\mu_s}
= \frac{m_\chi\sqrt{(T_p^2+2m_pT_p)(T_\chi^2+2m_\chi T_\chi)}}{m_p^2 E_\chi^2 y}
\frac{d^2\sigma_{\rm DIS}}{dxdy}.
\label{eq:ddxsec_dis}
\end{equation}

For all four interaction models, the scattering
cross sections depend on both the DM mass
$m_\chi$ and the mediator mass $m_{\rm med}$.
In this work, we focus on light DM with
$m_\chi\lesssim0.1~{\rm GeV}$, for which the
kinematic limitations of conventional nuclear-recoil
searches can be substantially alleviated by the
boosting mechanism.
To investigate the impact of the mediator mass
on BBDM production and detection, we consider
two benchmark values,
$m_{\rm med}=0.3$ and $10~{\rm GeV}$,
throughout our analysis.
These benchmarks allow us to explore the
importance of finite-momentum-transfer effects
and their dependence on the Lorentz structure
of the underlying interaction.

\section{Blazar-Boosted Dark Matter Flux}
\label{sec:BBDMflux}
In the previous section we have established the DM--proton scattering cross sections. In order to calculate the BBDM flux, it is necessary to know the blazar jet spectrum and the DM density profiles in the vicinity of the central SMBHs. Here we just give a very brief description of several key steps, and more detailed discussions can be found in Refs. \cite{Wang_2022,Granelli:2022ysi,DeMarchi:2025uoo}. 
\begin{table}[t]
    \centering
    \renewcommand{\arraystretch}{1.2}
    \setlength{\tabcolsep}{11.2pt}

    \begin{tabular}{ccc}

        \noalign{\hrule height 1.2pt}
        
        \multicolumn{3}{
            >{\columncolor{gray!12}[\tabcolsep][\tabcolsep]}c
        }{\textbf{(Lepto-)Hadronic Model Parameters}} \\
        
        \noalign{\hrule height 0.5pt}

        \textbf{Parameter}
        & \textbf{TXS 0506+056}
        & \textbf{BL Lacertae} \\

        \noalign{\hrule height 0.7pt}

        $z$
        & 0.337 & 0.069 \\

        $d_L$ (Mpc)
        & 1835.4 & 322.7 \\

        $M_{\rm BH}$ ($M_\odot$)
        & $3.09\times10^8$
        & $8.65\times10^7$ \\


        $\mathcal{D}$
        & $40^{\star}$ & 15 \\

        $\Gamma_B$
        & 20 & 15 \\

        $\theta_{\rm LOS}$ ($^\circ$)
        & 0 & 3.82 \\

        $\alpha_p$
        & $2.0$ & 2.4 \\

        $\gamma'_{\min,p}$
        & 1.0 & 1.0 \\

        $\gamma'_{\max,p}$
        & $(5.5\times10^7)^{\star}$
        & $1.9\times10^9$ \\

        $L_p$ ($\mathrm{erg\,s^{-1}}$)
        & $(2.55\times10^{48})^{\star}$
        & $9.8\times10^{48}$ \\

        \noalign{\hrule height 1.2pt}

    \end{tabular}

    \caption{
        Astrophysical parameters adopted in the calculation
        of the BBDM flux from TXS~0506+056 \cite{Cerruti_2018,TXSerror} and BL Lacertae \cite{Boettcher:2013wxa}.
        The quantities marked with a star correspond to
        the mean values of the parameter ranges reported
        in the corresponding SED analysis \cite{TXSerror}. The redshift $z$ \cite{BLRedshift, Paiano_2018}, luminosity distance $d_L$, and BH mass $M_\BH$ \cite{Titarchuk:2017jwu, Padovani_2019} for the two considered sources are also reported.
    }
    \label{tab:blazar}
\end{table}

Following Ref.~\cite{Wang_2022},  we also adopt the ``blob geometry" to describe the blazar jet \cite{Dermer:2009zz}, in which relativistic protons are assumed to be isotropically distributed with a power-law energy spectrum characterized by the spectral index $\alpha_p$. The blob moves along the jet axis with a velocity $\beta_B$, corresponding to a bulk Lorentz factor $\Gamma_B=(1-\beta_B^2)^{-1/2}$. The angle between the jet axis and the observer's LOS is denoted by $\theta_{\rm LOS}$.
By performing a Lorentz transformation from the blob rest frame to the rest frame of the central BH, the proton spectrum can be expressed as
\begin{align}
\frac{d\Gamma_p}{dT_p d\Omega}
={}&
\frac{c_p}{4\pi}
\left(1+\frac{T_p}{m_p}\right)^{-\alpha_p}
\nonumber\\
&\times
\frac{
\beta_p(1-\beta_p\beta_B\mu)^{-\alpha_p}
\Gamma_B^{-\alpha_p}
}{
\sqrt{
(1-\beta_p\beta_B\mu)^2
-(1-\beta_p^2)(1-\beta_B^2)
}
},
\label{eq:proton_spectrum}
\end{align}
where $T_p$ and $\beta_p=[1-m_p^2/(T_p+m_p)^2]^{1/2}$ are the kinetic energy and velocity of the proton, respectively, and $\mu$ is the cosine of the angle between the proton momentum and the jet axis. The normalization constant $c_p$ is determined by the proton luminosity $L_p$ \cite{Wang_2022,Granelli:2022ysi,DeMarchi:2025uoo}. 
In this work, we consider two representative blazars, TXS~0506+056 and BL Lacertae. The astrophysical parameters adopted in our analysis are summarized in Table~\ref{tab:blazar}, following previous studies based on their spectral energy distributions (SEDs).

The adiabatic growth of an SMBH within a DM halo can substantially enhance the DM density in its vicinity, giving rise to a dense DM spike~\cite{Gondolo_1999}. For an initial density profile $\rho_{\rm ini}(r)\propto r^{-\gamma}$, the post-evolution density profile follows $\rho'(r)\propto r^{-(9-2\gamma)/(4-\gamma)}$. In our analysis, we adopt $\gamma=1$, which
corresponds to an initial Navarro-Frenk-White (NFW) profile \cite{Navarro:1996gj}, and normalize the spike according
to \cite{Ullio_2001,Gebhardt_2009,Neumayer_2010,Gorchtein:2010xa,Wang_2022}
\begin{equation}\label{eq:DM_condition}
\int_{4R_S}^{10^5 R_S} 4\pi r^2 \rho'(r) dr \simeq M_\BH\,,
\end{equation}
where $R_S$ is the Schwarzschild radius of the central BH. The inner boundary at $4R_S$ accounts for the capture of DM particles by the SMBH, while the outer boundary at $10^5R_S$ corresponds to a characteristic radial
scale relevant to SMBH mass estimates \cite{Gorchtein:2010xa}.
However, DM annihilation can deplete the spike in its innermost region, limiting the DM density to a characteristic saturation density $\rho_\text{core}\simeq m_\chi/(\left \langle  \sigma v_{\rm rel} \right \rangle t_\text{BH})$, where $\langle\sigma v_{\rm rel}\rangle$ is the
velocity-averaged DM annihilation cross section and $t_{\rm BH}$ is the characteristic age of the SMBH~\cite{Gondolo_1999}. Throughout this work, we adopt $t_{\rm BH}=10^9~{\rm yr}$ as a benchmark value. The resulting DM density profile is parametrized as \cite{Gondolo_1999}
\begin{equation}
    \rho_{\mathrm{DM}}(r) = \frac{\rho'(r)\rho_{\mathrm{core}}}{\rho'(r) + \rho_{\mathrm{core}}}.
\end{equation}

Given the interaction models introduced in Sec.~\ref{sec:interaction}, the corresponding annihilation rates can be estimated. For the DM mass range considered in this work,
$m_\chi\lesssim 0.1~{\rm GeV}$, and the two benchmark mediator masses, $m_{\rm med}=0.3$ and $10~{\rm GeV}$, annihilation into mediator pairs or meson pairs is kinematically forbidden in the nonrelativistic limit. Nevertheless, annihilation into photons, electron--positron
pairs, and a neutral pion accompanied by a photon can proceed through loop-induced interactions or low-energy hadronic processes.
In the following, we estimate the corresponding
annihilation rates in the nonrelativistic limit.
The mediator decay widths are neglected, as annihilation occurs sufficiently far from the mediator resonances for the mass range considered here.

For the scalar interaction, DM can annihilate into
two photons through charged-pion and charged-kaon
loops. Following the chiral effective field theory
(ChEFT) calculations in
Refs.~\cite{Batell:2018fqo,AvisKozar:2026lzi}, the corresponding
annihilation cross section is approximately given by
\begin{equation}
\begin{aligned}
\left \langle\sigma v_{\rm rel}\right \rangle_{\gamma\gamma}^{S}
\simeq {}&
\frac{\alpha^2 B_0^2 g_{S\chi}^2 g_{Sq}^2}
{576\pi^3}
\left(
\frac{1}{m_{\pi^\pm}^2}
+\frac{1}{m_{K^\pm}^2}
\right)^2
\frac{m_\chi^4 v_{\rm rel}^2}
{(m_\phi^2-4m_\chi^2)^2},
\end{aligned}
\label{eq:ann_scalar}
\end{equation}
where $\alpha$ is the electromagnetic fine-structure constant, $B_0\simeq 2.8~{\rm GeV}$ is a low-energy constant in ChEFT, and $m_{\pi^\pm}$ and $m_{K^\pm}$ are the charged-pion and charged-kaon masses, respectively.
Here, $v_{\rm rel}$ denotes the relative velocity of the annihilating DM particles, for which we adopt $v_{\rm rel}=0.1$ as a benchmark value. As expected, the scalar-mediated annihilation rate is $p$-wave suppressed.

For the vector interaction, annihilation into two
photons through a single vector mediator is forbidden
by Furry's theorem  \cite{PhysRev.51.125}.
The relevant annihilation channels in the mass range of interest are instead $e^+e^-$, $\pi^0\gamma$, and $3\gamma$.
Annihilation into $e^+e^-$ proceeds through
loop-induced kinetic mixing between the vector
mediator and the photon.
For flavor-universal quark couplings, the leading
charged-meson contributions to kinetic mixing
vanish~\cite{Diamond:2023fsm,2512.20825}.
Following the proton-loop prescription adopted in
our previous work~\cite{Wang:2025ztb}, we obtain
\begin{equation}
\begin{aligned}
\left \langle\sigma v_{\rm rel}\right \rangle_{e^+e^-}^{V}
\simeq
\frac{\alpha^2 L_V^2 g_{V\chi}^2 g_{Vq}^2 m_\chi^2}
{\pi^3(m_V^2-4m_\chi^2)^2}
\left(1+\frac{m_e^2}{2m_\chi^2}\right)
\sqrt{1-\frac{m_e^2}{m_\chi^2}},
\end{aligned}
\label{eq:ann_vector_ee}
\end{equation}
where $m_e$ is the electron mass and
$L_V=\ln(4\pi)-\gamma_E$ under the matching
prescription adopted here, with $\gamma_E$ being
the Euler--Mascheroni constant.
This annihilation channel is kinematically accessible
for $m_\chi>m_e$.

For $m_\chi>m_{\pi^0}/2$, annihilation
into a neutral pion and a photon becomes possible
through the anomalous Wess--Zumino--Witten
interaction~\cite{1907.11846,2512.20825}.
The corresponding annihilation cross section is
approximately given by
\begin{equation}
\begin{aligned}
\left \langle\sigma v_{\rm rel}\right \rangle_{\pi^0\gamma}^{V}
\simeq
\frac{9\alpha g_{V\chi}^2 g_{Vq}^2 m_\chi^4}
{8\pi^4 f_\pi^2(m_V^2-4m_\chi^2)^2}
\left(1-\frac{m_{\pi^0}^2}{4m_\chi^2}\right)^3,
\end{aligned}
\label{eq:ann_vector_pigamma}
\end{equation}
where $m_{\pi^0}$ is the neutral-pion mass and
$f_\pi\simeq 92.4~{\rm MeV}$ is the pion decay constant.
This channel can become comparable to, or even
dominate over, the $e^+e^-$ channel toward the upper end of the DM mass range considered here.

Although annihilation into three photons is generally subdominant when the $e^+e^-$ channel is open, it remains kinematically accessible below the electron threshold.
In the Euler--Heisenberg limit, the contribution
from a charged fermion loop is given by
\cite{1705.00619}
\begin{equation}
\left \langle\sigma v_{\rm rel}\right \rangle_{3\gamma}^{V,f}
\simeq
\frac{34\alpha^3 g_{V\chi}^2 g_{Vf}^2}
{30375\pi^4}
\frac{m_\chi^{10}}
{m_f^8(m_V^2-4m_\chi^2)^2},
\label{eq:ann_vector_3gamma}
\end{equation}
where $m_f$ and $g_{Vf}$ denote the mass and vector coupling of the charged fermion, respectively.
For the electron-loop contribution, we adopt the
loop-induced coupling
$g_{Ve}=\alpha g_{Vq}L_V/\pi$.
Owing to its strong dependence on the ratio
$m_\chi/m_f$, this annihilation channel is highly
suppressed at sufficiently small DM masses.

For the pseudoscalar interaction, annihilation into
two photons arises from the mass mixing of the
pseudoscalar mediator with neutral pseudoscalar mesons.
In the nonrelativistic and small-mixing limits,
the corresponding annihilation cross section is
given by~\cite{AvisKozar:2026lzi}
\begin{equation}
\begin{aligned}
\left \langle\sigma v_{\rm rel}\right \rangle_{\gamma\gamma}^{P}
\simeq {}&
\frac{g_{P\chi}^2 m_\chi^4}
{4\pi(m_a^2-4m_\chi^2)^2}
\\
&\times
\left|
\sum_{j=\pi^0,\eta,\eta'}
\frac{\Delta_j c_{j\gamma}}
{4m_\chi^2-m_j^2+i m_j\Gamma_j}
\right|^2,
\end{aligned}
\label{eq:ann_pseudoscalar}
\end{equation}
where $\Delta_j$ denotes the mediator--meson
mass-squared mixing parameter, while $m_j$ and
$\Gamma_j$ are the mass and total decay width
of meson $j$, respectively.
The meson--photon coupling $c_{j\gamma}$ is defined
through
$\mathcal{L}\supset
-c_{j\gamma}jF_{\mu\nu}\widetilde{F}^{\mu\nu}/4$,
with its magnitude determined from the measured
two-photon decay width,
$|c_{j\gamma}|^2=64\pi\Gamma_{j\to\gamma\gamma}/m_j^3$. Unlike scalar-mediated annihilation, this process is not velocity suppressed at leading order in the nonrelativistic expansion.
Moreover, the intermediate neutral-meson propagators introduce a nontrivial dependence of the annihilation rate on the DM mass.

For the axial-vector interaction,
annihilation into two photons can proceed through
the derivative mixing of the axial-vector mediator with neutral pseudoscalar
mesons~\cite{AvisKozar:2026lzi,2512.20825}.
In the nonrelativistic and small-mixing limits,
we obtain
\begin{equation}
\begin{aligned}
\left \langle\sigma v_{\rm rel}\right \rangle_{\gamma\gamma}^{A}
\simeq {}&
\frac{g_{A\chi}^2 m_\chi^6}{\pi m_A^4}
\left|
\sum_{j=\pi^0,\eta,\eta'}
\frac{d_j c_{j\gamma}}
{4m_\chi^2-m_j^2+i m_j\Gamma_j}
\right|^2,
\end{aligned}
\label{eq:ann_axial}
\end{equation}
where $d_j$ denotes the mediator--meson derivative mixing parameter.
The contraction of the axial-vector propagator
with the derivative mixing vertex cancels the
mediator pole, leading to the $m_A^{-4}$
dependence in Eq.~(\ref{eq:ann_axial}).
For convenience, the numerical values of the
relevant meson parameters and the mixing parameters normalized to the mediator--quark couplings are summarized in Table~\ref{tab:meson_parameters}.
\begin{table}[t]
    \centering
    \renewcommand{\arraystretch}{1.20}
    \setlength{\tabcolsep}{10pt}
    \setlength{\aboverulesep}{0pt}
    \setlength{\belowrulesep}{0pt}
    \begin{tabular}{cccc}
        \toprule[1.2pt]
        \rowcolor{gray!12}[\tabcolsep][\tabcolsep]
        \multicolumn{4}{c}{
            \textbf{Neutral-Meson Parameters}
        } \\
        \midrule[0.6pt]
        \textbf{Parameter}
            & $\boldsymbol{\pi^0}$
            & $\boldsymbol{\eta}$
            & $\boldsymbol{\eta'}$ \\
        \midrule[0.8pt]
        $m_j$ (GeV)
            & 0.13498 & 0.54786 & 0.95778 \\
        $\Gamma_j$ (keV)
            & 0.00781 & 1.31 & 188 \\
        $c_{j\gamma}$ ($\mathrm{GeV}^{-1}$)
            & 0.0251 & 0.0251 & 0.0315 \\
        $\Delta_j/g_{Pq}$ ($\mathrm{GeV}^{2}$)
            & 0.00797 & 0.330 & 1.35 \\
        $d_j/g_{Aq}$ (GeV)
            & $-0.00148$ & $-0.0615$ & 0.497 \\
        \bottomrule[1.2pt]
    \end{tabular}
    \caption{
        Neutral-meson parameters adopted in the
        calculation of pseudoscalar- and
        axial-vector-mediated DM annihilation rates.
        The meson masses and decay widths are taken
        from Ref.~\cite{ParticleDataGroup:2024cfk},
        while the mixing parameters are evaluated
        following Ref.~\cite{AvisKozar:2026lzi}.
        The magnitudes of the two-photon couplings
        are extracted from the measured two-photon
        decay widths.
    }
    \label{tab:meson_parameters}
\end{table}

To illustrate the relative importance of DM annihilation in the four interaction scenarios, we consider $m_\chi=10~{\rm MeV}$ and
$g_{i\chi}=g_{iq}=0.01$, with $i=S,V,P,A$.
For $m_{\rm med}=0.3~{\rm GeV}$, the representative annihilation rates are of the order of $10^{-37}$, $10^{-32}$, $10^{-34}$, and
$10^{-40}~{\rm cm^3\,s^{-1}}$ for the scalar, vector, pseudoscalar, and axial-vector interactions, respectively.
Increasing the mediator mass to $10~{\rm GeV}$
further suppresses these rates by approximately six orders of magnitude at fixed couplings.
For the benchmark spike configurations considered
in this work and $m_\chi=10~{\rm MeV}$,
the depletion of the DM spikes becomes noticeable when
$\langle\sigma v_{\rm rel}\rangle
\gtrsim 10^{-35}~{\rm cm^3\,s^{-1}}$. We therefore consistently account for DM annihilation when calculating the BBDM flux and deriving the projected sensitivities of paleodetectors.

Given the DM density profile, the relevant astrophysical quantity governing BBDM production is the DM column density along the jet,
\begin{equation}
\Sigma_{\rm DM}(r)
=
\int_{r_{\min}}^r
\rho_{\rm DM}(r')\,dr',
\label{eq:DM_column_density}
\end{equation}
where we adopt $r_{\rm min}=4R_S$ as the inner
boundary of the production region.
Owing to the steep radial dependence of the DM spike,
the column density rapidly approaches an asymptotic
value at large radii, which we denote by
$\Sigma_{\rm DM}^{\rm tot}$.
A detailed discussion of the dependence of $\Sigma_{\rm DM}^{\rm tot}$ on the DM density profile and the inner integration boundary can be found in Ref.~\cite{Wang_2022}.

With the proton spectrum and DM column density specified above, we are now in a position to calculate the BBDM flux, including both elastic scattering and DIS.
For elastic scattering, the scattering angle is uniquely determined by the incident proton kinetic energy $T_p$ and the DM recoil energy $T_\chi$. Energy--momentum conservation in the initial DM rest frame yields \cite{Wang_2022,Granelli:2022ysi,DeMarchi:2025uoo}
\begin{equation}
\mu_s^{\rm EL}(T_p,T_\chi)
=
\frac{(T_p+m_p+m_\chi)T_\chi}
{\sqrt{(T_p^2+2m_pT_p)(T_\chi^2+2m_\chi T_\chi)}}.
\label{eq:elastic_scattering_angle}
\end{equation}
where $\mu_s$ denotes the cosine of the angle between the incident proton momentum and the outgoing DM momentum.

In contrast, the invariant mass of the hadronic final state in DIS is not fixed, and $\mu_s$ therefore remains an independent kinematic variable. For convenience, the elastic scattering and DIS contributions can be combined into a unified double-differential cross section,
\begin{equation}
\frac{d^2\sigma_{\chi p}}{dT_\chi d\mu_s}
=\frac{d\sigma_{\chi p}^{\rm EL}}{dT_\chi}
\delta\left[
\mu_s-\mu_s^{\rm EL}(T_p,T_\chi)
\right]+
\frac{d^2\sigma_{\chi p}^{\rm DIS}}
{dT_\chi d\mu_s},
\label{eq:combined_cross_section}
\end{equation}
where the Dirac delta function enforces the kinematic
constraint for elastic scattering.
The resulting differential BBDM flux at Earth is then given by
\begin{align}
\frac{d\Phi_\chi}{dT_\chi}
={}&
\frac{\Sigma_{\rm DM}^{\rm tot}}
{2\pi m_\chi d_L^2}
\int_{T_p^{\min}(T_\chi)}^\infty dT_p
\int_0^{2\pi}d\phi_s
\int_{0}^{1}d\mu_s
\nonumber\\
&\times
\frac{d^2\sigma_{\chi p}}{dT_\chi d\mu_s}
\frac{d\Gamma_p}{dT_p d\Omega},
\label{eq:BBDM_flux}
\end{align}
where $d_L$ is the luminosity distance of the blazar,
and $T_p^{\rm min}(T_\chi)$ is the minimum proton
kinetic energy required to transfer a kinetic energy
$T_\chi$ to a DM particle,
\begin{equation}
    T_p^{\text{min}}(T_\chi) = \left( \frac{T_\chi}{2} - m_p \right) 
\left[ 1 \pm \sqrt{1 + \frac{2T_\chi}{m_\chi} 
\frac{(m_p + m_\chi)^2}{(2m_p - T_\chi)^2}} \right],
\label{eq:Tklimits}
\end{equation}
with the upper (lower) sign applying to
$T_\chi>2m_p$ ($T_\chi<2m_p$).
The angular dependence of the proton spectrum in Eq. \eqref{eq:proton_spectrum} enters through $\mu$, which is related to the scattering variables $(\mu_s,\phi_s)$ by
\begin{equation}
\mu=
\mu_s\cos\theta_{\rm LOS}
+
\sqrt{1-\mu_s^2}
\sin\theta_{\rm LOS}\sin\phi_s.
\label{eq:angular_relation}
\end{equation}
\begin{figure*}[t]
\centering
\begin{minipage}[t]{0.48\textwidth}
    \centering
    \includegraphics[width=\linewidth]{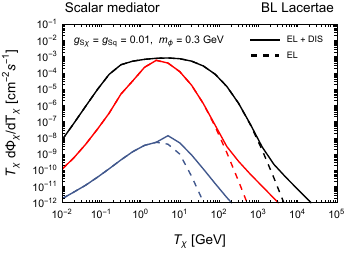}
\end{minipage}
\hfill
\begin{minipage}[t]{0.48\textwidth}
    \centering
    \includegraphics[width=\linewidth]{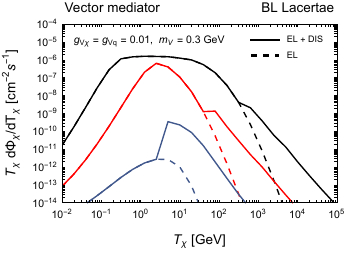}
\end{minipage}

\vspace{0.3cm}

\begin{minipage}[t]{0.48\textwidth}
    \centering
    \includegraphics[width=\linewidth]{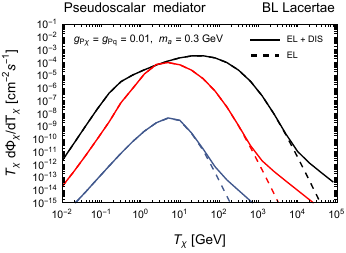}
\end{minipage}
\hfill
\begin{minipage}[t]{0.48\textwidth}
    \centering
    \includegraphics[width=\linewidth]{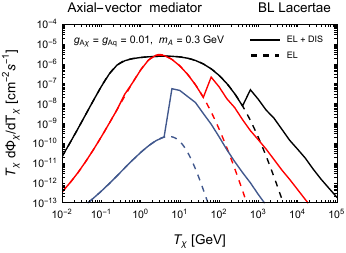}
\end{minipage}
\caption{BBDM flux spectra from BL Lacertae for the four interaction models considered in this work.
The solid curves include both elastic scattering and DIS, while the dashed curves represent elastic scattering alone. The black, red, and blue curves correspond to
$m_\chi=10^{-3}$, $10^{-2}$, and $10^{-1}~\mathrm{GeV}$,
respectively. For all four models, we take $g_{i\chi}=g_{iq}=0.01$
(with $i=S,V,P,A$) and $m_{\rm med}=0.3~\mathrm{GeV}$.}
\label{fig:BBDM_flux}
\end{figure*}

Figure~\ref{fig:BBDM_flux} shows the BBDM flux spectra from BL~Lacertae for the four interaction models. For illustration, we consider three representative DM masses, $m_\chi=1$, $10$, and $100~{\rm MeV}$, and adopt $g_{i\chi}=g_{iq}=0.01$
($i=S,V,P,A$) and $m_{\rm med}=0.3~{\rm GeV}$.
The solid curves include contributions from both
elastic scattering and DIS, while the dashed curves include only elastic scattering.
For all four interaction models, the inclusion of DIS enhances the BBDM flux at high energies, where elastic scattering is suppressed by the form factors.  The relative importance of DIS depends on both the DM mass and the Lorentz structure of the underlying interaction.
In particular, the strong suppression of pseudoscalar scattering at small momentum transfers leads to a relatively hard BBDM spectrum.

The inclusion of DIS is therefore important for
reliably predicting the high-energy component of the BBDM flux, which is particularly relevant to
paleodetectors, as energetic BBDM particles can induce nuclear recoils that populate the long-track region of the track-length spectrum.

\section{BBDM-induced track-length spectra}
\label{sec:BBDMtrack}
Having obtained the BBDM flux in the previous section, we now calculate the corresponding signal in paleodetectors. Unlike conventional direct-detection experiments, which measure the energy deposited by individual scattering events, paleodetectors record damage tracks produced by recoiling nuclei in ancient minerals. The relevant observable is therefore the track-length spectrum, which depends on both the nuclear-recoil spectrum and the response of the target mineral to recoiling nuclei.
In this work, we adopt olivine [Mg$_{1.6}$Fe$_{0.4}$(SiO$_4$)] as the target material. Olivine is an abundant silicate mineral in the Earth's mantle and can preserve nuclear-recoil damage tracks over geological timescales under suitable conditions, rendering it a promising target material for paleodetectors \cite{Fung:2025cub,calabreseday2026}.


\subsection{Nuclear-recoil spectra}
\label{subsec:nuclear_recoil}
For a given BBDM flux, the differential number of recoil events
for nuclear species $i$ in a mineral sample with exposure
$\epsilon$ is given by
\begin{equation}
    \frac{dR_i}{dT_i}
    =
    \frac{\epsilon \xi_i}{m_i}
    \int_{T_\chi^{\min}(T_i)}^\infty
    dT_\chi\,
    \frac{d\sigma_{\chi i}}{dT_i}
    \frac{d\Phi_\chi}{dT_\chi},
    \label{eq:nuclear_recoil_spectrum}
\end{equation}
where $T_i$, $m_i$, and $\xi_i$ denote the recoil energy,
mass, and mass fraction of nuclear species $i$ in the target
mineral, respectively. The differential BBDM flux,
$d\Phi_\chi/dT_\chi$, is given by
Eq.~(\ref{eq:BBDM_flux}), and $T_\chi^{\min}(T_i)$ is the
minimum kinetic energy required for a BBDM particle to
produce a nuclear recoil of energy $T_i$. Its expression can be obtained from
Eq. \eqref{eq:Tklimits} by appropriately interchanging the incident-particle and target-particle masses.

In this work we focus on the track length shorter than $\mathcal{O}(10^4)$ nm, which corresponding to the momentum transfer between DM and the constituent nuclei of olivine less than $\mathcal{O}(0.1)$ GeV. Therefore, our analysis focuses exclusively on elastic DM–nucleus scattering, while inelastic scattering processes are neglected. 


%
For scalar-mediated interactions, the interaction is SI, leading to a coherent enhancement of the nuclear cross section proportional to $A_i^2$,
where $A_i$ is the mass number of the target nucleus. The differential cross section is given by
\begin{align}
\frac{d\sigma^{\text{EL},S}_{\chi i}}{dT_i}=&
\frac{A_i^2 g_{Sp}^2 g_{S\chi}^2 m_i}
{32\pi \beta_\chi^2 \left(Q^2+m_\phi^2\right)^2}\nonumber\\
&\times \Biggl(
\frac{16m_\chi^2}{E_\chi^2}
+\frac{4Q^2}{E_\chi^2}
\Biggl)\widehat{G}_S^2(Q^2)F_\text{Helm}^2(Q^2),
\label{eq:dsigma_dTi_S}
\end{align}
where $F_{\mathrm{Helm}}(Q^2)$ is the Helm nuclear form
factor \cite{PhysRev.104.1466,Lewin:1995rx,Xia:2021vbz,Wang:2025ztb}, which accounts for the loss of coherence at
finite momentum transfer.

Similar to the scalar interaction, vector-mediated scattering
predominantly gives rise to SI nuclear scattering. The corresponding differential cross section
reads
\begin{align}
\frac{d\sigma^{\text{EL},V}_{\chi i}}{dT_i}&=
\frac{A_i^2g_{Vp}^2 g_{V\chi}^2 m_i}
{2\pi \beta_\chi^2 \left(Q^2+m_V^2\right)^2}\nonumber\\
&\times\left(
1-\frac{T_i}{E_\chi}
-\frac{
m_i T_i
}{2 E_\chi^2}\right)\widehat{F}_1^2(Q^2)F_\text{Helm}^2(Q^2),
\label{eq:dsigma_dTi_V}
\end{align}

In contrast to the scalar and vector interactions,
pseudoscalar-mediated scattering predominantly gives rise
to SD nuclear scattering. Within the
nuclear-response approximation adopted in this work,
the differential cross section is given by
\begin{align}
\frac{d\sigma^{\text{EL},P}_{\chi i}}{dT_i}=&
\frac{g_{Pp}^2 g_{P\chi}^2 m_i}
{24\pi \beta_\chi^2 \left(Q^2+m_a^2\right)^2}\frac{J+1}{J}\left[\langle S_p \rangle+\langle S_n \rangle\right]^2\quad\nonumber\\
&\quad\times\left(\frac{Q^4}{E_\chi^2 m_p^2}
\right)\widehat{G}_5^2(Q^2)F_\text{SD}^2(Q),
\label{eq:dsigma_dTi_P}
\end{align}
where $J$ is the total nuclear spin, and
$\langle S_p\rangle$ and $\langle S_n\rangle$
are the proton and neutron spin expectation values, respectively.
The explicit $Q^4$ dependence strongly suppresses the
scattering cross section at small momentum transfers, making pseudoscalar-mediated nuclear recoils particularly sensitive to the high-energy component of the BBDM flux.

Axial-vector-mediated scattering also predominantly gives rise to SD nuclear recoils, with a differential cross section given by
\begin{align}
&\frac{d\sigma^{\text{EL},A}_{\chi i}}{dT_i}=
\frac{2g_{Ap}^2 g_{A\chi}^2 m_i}
{3\pi \beta_\chi^2 \left(Q^2+m_A^2\right)^2}\frac{J+1}{J}\left[\langle S_p \rangle+\langle S_n \rangle\right]^2\quad\nonumber\\
&\quad\times\left(1-\frac{T_i}{E_\chi}
+\frac{m_\chi^2}{E_\chi^2}+\frac{Q^2}{4E_\chi^2}
\right)\widehat{G}_A^2(Q^2)F_\text{SD}^2(Q),
\label{eq:dsigma_dTi_A}
\end{align}
In the above expressions, $E_\chi=T_\chi+m_\chi$
and $\beta_\chi=(1-m_\chi^2/E_\chi^2)^{1/2}$
are the total energy and velocity of the incident
BBDM particle, respectively, and $Q^2=2m_iT_i$
is the negative of the squared four-momentum
transfer.
The effective mediator--proton couplings and the
nucleon-level form factors are the same as those
introduced in Sec.~\ref{sec:elatic}.

For SD scattering, we adopt the following approximate
nuclear form factor:
\begin{equation}
    F_{\mathrm{SD}}^2(Q)
    =
    \left[
        \frac{\sin(Qr_n)}{Qr_n}
    \right]^2,
    \label{eq:SD_nuclear_form_factor}
\end{equation}
where $r_n\simeq 1.0A_i^{1/3}\,\mathrm{fm}$ characterizes
the effective nuclear radius. 

Within this treatment, only isotopes with nonzero nuclear
spin contribute to SD scattering. For olivine, the relevant
isotopes are $^{17}\mathrm{O}$, $^{25}\mathrm{Mg}$,
$^{29}\mathrm{Si}$, and $^{57}\mathrm{Fe}$.
Their nuclear-spin parameters, adopted from
Ref.~\cite{Chan_2022}, are summarized in
Table~\ref{tab:spin_parameters}.
The corresponding isotopic abundances are taken into
account in calculating the nuclear-recoil spectra.

\begin{table}[t]
    \centering
    \renewcommand{\arraystretch}{1.2}
    \setlength{\tabcolsep}{18pt}

    \begin{tabular}{cccc}

        \noalign{\hrule height 1.2pt}

        \rowcolor{gray!12}[\tabcolsep][\tabcolsep]
        \textbf{Nucleus}
        & $\boldsymbol{J}$
        & $\boldsymbol{\langle S_p\rangle}$
        & $\boldsymbol{\langle S_n\rangle}$ \\

        \noalign{\hrule height 0.7pt}

        ${}^{17}\mathrm{O}$
        & $5/2$ & $-0.036$ & $0.508$ \\

        ${}^{25}\mathrm{Mg}$
        & $5/2$ & $0.040$ & $0.376$ \\

        ${}^{29}\mathrm{Si}$
        & $1/2$ & $0.054$ & $0.204$ \\

        ${}^{57}\mathrm{Fe}$
        & $1/2$ & $0.000$ & $0.500$ \\

        \noalign{\hrule height 1.2pt}
    \end{tabular}
    \caption{
        Nuclear spin quantum numbers and proton and neutron
        spin expectation values for the isotopes with nonzero nuclear spin in olivine. The nuclear-spin parameters are adopted from Ref.~\cite{Chan_2022}.
    }
    \label{tab:spin_parameters}
\end{table}

\subsection{Monte Carlo modeling of recoil tracks}
\label{subsec:track_conversion}
To convert the nuclear-recoil spectra into observable track-length spectra, it is necessary to characterize the response of the target mineral to recoiling nuclei. In general, recoils of a given nuclear species and
initial energy do not produce tracks of a unique
length, owing to the stochastic nature of energy
loss and collisions with lattice atoms.
We therefore introduce the conditional probability density $P_i(x|T_i)$, which describes the distribution of track lengths $x$ produced by a recoiling nucleus of species $i$ with an initial recoil energy $T_i$.
The differential track-length spectrum is then given by
\begin{equation}
    \frac{dR}{dx}
    =
    \sum_i
    \int dT_i\,
    \frac{dR_i}{dT_i}
    P_i(x|T_i).
    \label{eq:track_response}
\end{equation}
In the conventional stopping-power (SP) approximation,
the recoil energy is mapped onto a unique track length
$\bar{x}_i(T_i)$, corresponding to
$P_i(x|T_i)=\delta[x-\bar{x}_i(T_i)]$.
For a monotonic relation between the recoil energy and
the track length, Eq.~(\ref{eq:track_response})
then reduces to
\begin{equation}
    \frac{dR}{dx}
    =
    \sum_i
    \left.
        \frac{dR_i}{dT_i}
        \left|\frac{dT_i}{dx}\right|
    \right|_{T_i=\bar{x}_i^{-1}(x)}.
    \label{eq:track_SP}
\end{equation}
Although computationally convenient, this deterministic treatment neglects event-by-event fluctuations in the track-formation process.
Such fluctuations can be particularly relevant for BBDM searches, in which the sensitivity relies in part on the number of signal and background events in the long-track region.

To account for these fluctuations, we employ MC simulations using the Ion Distribution and Quick Calculation of Damage mode implemented in
\texttt{TRIM}~\cite{10.1007/978-3-642-68779-2_5,Ziegler2010SRIM}. For each nuclear species and initial recoil energy, we extract the spatial coordinates of vacancies associated with the propagation of the PKA through the target mineral.
The recoil trajectory is reconstructed by connecting successive vacancy sites with linear segments, and the track length is estimated from the cumulative length of the reconstructed trajectory.
\begin{figure}
\centering
\includegraphics[width=0.46\textwidth]{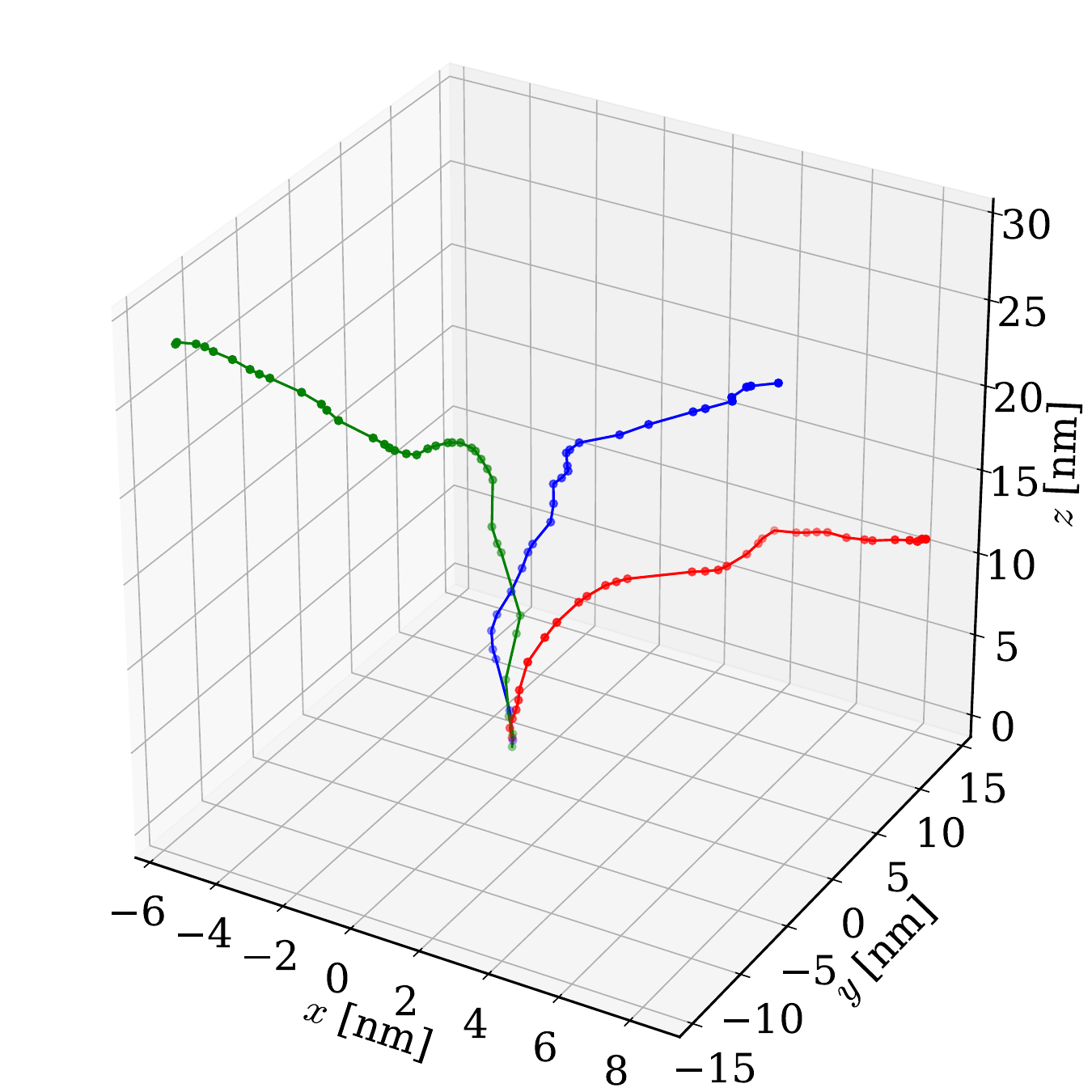}
\caption{Three representative recoil tracks produced by $10~{\rm keV}$ Mg nuclei in olivine, reconstructed from vacancy coordinates obtained with \texttt{TRIM} MC simulations.
The recoiling nuclei initially propagate along
the $z$ direction. The markers indicate individual vacancy positions, while the solid curves represent the reconstructed recoil trajectories.}
\label{fig:tracks}
\end{figure}

Figure~\ref{fig:tracks} shows three representative recoil tracks produced by 10~keV Mg nuclei in olivine, with the incident nuclei initially moving along the $z$ direction. Despite having the same initial recoil energy, the three events exhibit different trajectories and track lengths, illustrating the stochastic nature of track formation. 
For each nuclear species and recoil energy considered, we simulate $10^4$ recoil events to obtain the corresponding track-length distribution.
\begin{figure}
\centering
\includegraphics[width=0.46\textwidth]{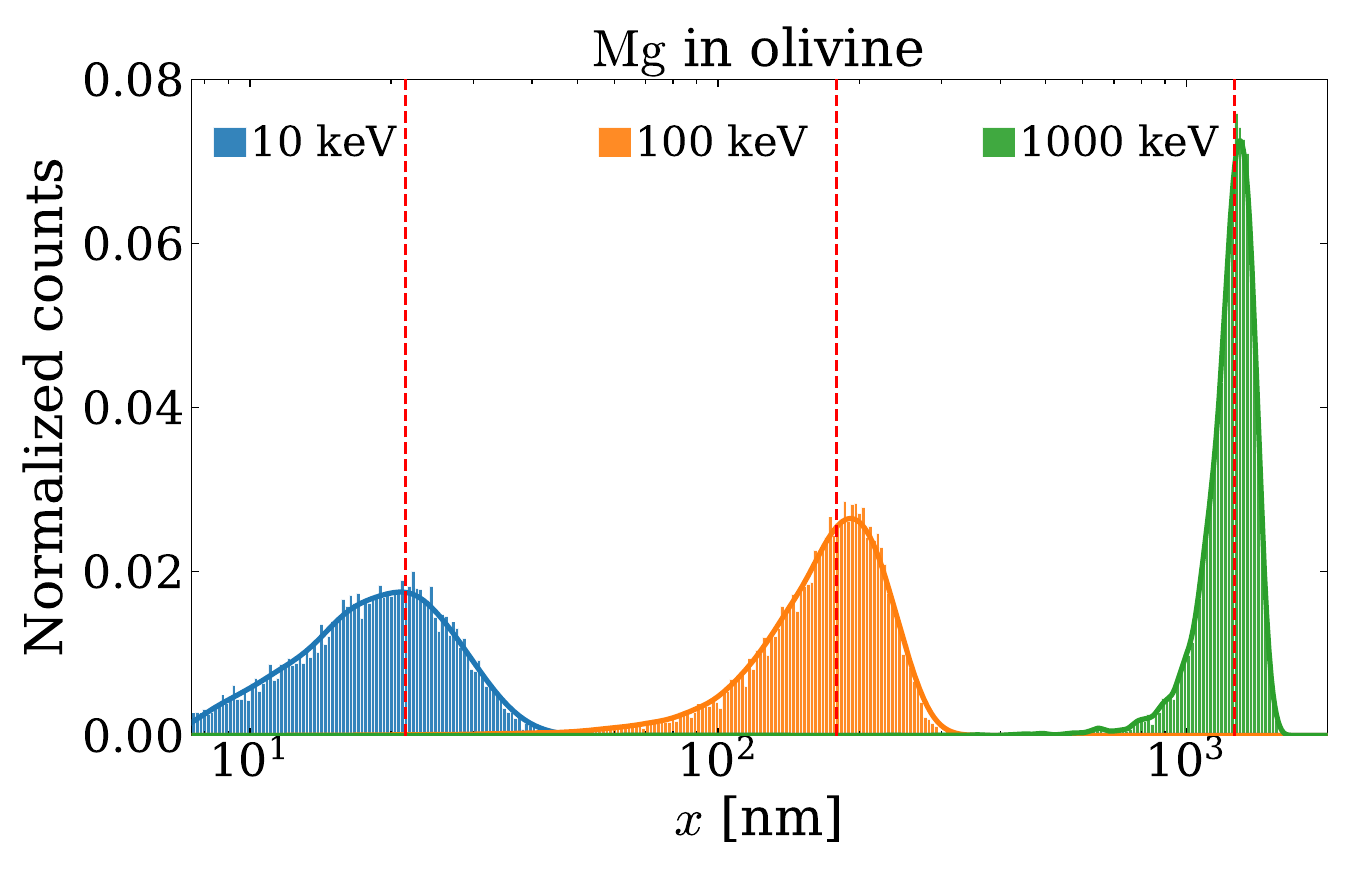}
\caption{Normalized track-length distributions for Mg
recoils in olivine at three benchmark recoil
energies, $T_i=10$, $100$, and $1000~{\rm keV}$.
The histograms represent the results of TRIM
MC simulations, while the solid curves are
obtained using weighted KDE in logarithmic
track-length space.
The vertical red dashed lines indicate the
corresponding track lengths predicted by the
conventional SP approximation.}
\label{fig:Normalised counts}
\end{figure}

As an illustration, Figure~\ref{fig:Normalised counts} shows the normalized track-length distributions for Mg recoils in olivine at three benchmark recoil energies, $T_i=10$, $100$, and $1000~{\rm keV}$. The histograms represent the results of the \texttt{TRIM} simulations, while the vertical red dashed lines indicate the corresponding track lengths predicted
by the conventional SP approximation. Although the SP predictions lie close to the peaks
of the MC distributions for the three recoil
energies considered, the latter exhibit finite
widths arising from fluctuations in the
track-formation process.
Consequently, a fraction of recoil events can
produce tracks that are substantially longer than
those predicted by the deterministic approximation.

To facilitate the subsequent numerical integration, we employ weighted kernel density estimation (KDE) with a Gaussian kernel~\cite{Rosenblatt1956RemarksOS,Parzen1962OnEO,silverman1986density} in logarithmic track-length space to construct smooth probability distributions from the MC histograms.
For the three benchmark recoil energies shown in Figure ~\ref{fig:Normalised counts}, we adopt bandwidths of $h=0.04$, $0.03$, and $0.01$
in $\log_{10}(x/{\rm nm})$ space for
$T_i=10$, $100$, and $1000~{\rm keV}$, respectively.
The resulting smooth distributions are represented by the solid curves in the figure.
The corresponding conditional probability densities $P_i(x|T_i)$ are then used in
Eq.~\eqref{eq:track_response}
to calculate the BBDM-induced track-length spectra.

\subsection{Detector readout and backgrounds}
\label{subsec:readout_background}
Several readout techniques have been proposed for
measuring nuclear-recoil tracks in paleodetectors,
generally involving a trade-off between spatial
resolution and the amount of target material that
can be analyzed~\cite{Baum:2018tfw,Drukier:2018pdy,Edwards:2018hcf,Baum:2021jak}.
The high-resolution scenario, based on helium ion beam
microscopy (HIBM), assumes a spatial resolution of
$1\,\mathrm{nm}$ and a sample mass of $10\,\mathrm{mg}$.
In contrast, the low-resolution scenario, based on
small-angle X-ray scattering (SAXS), assumes a spatial
resolution of $15\,\mathrm{nm}$ and a sample mass of
$100\,\mathrm{g}$.
Since BBDM particles can induce energetic nuclear
recoils that populate the long-track region, we adopt the SAXS readout scenario to benefit from the substantially larger achievable exposure.
Throughout this work, we assume a benchmark exposure of $\epsilon=100\,\mathrm{g\,Gyr}$ \cite{Baum:2018tfw,Drukier:2018pdy,Edwards:2018hcf,Baum:2021jak,Baum:2021chx,Bramante:2021dyx,Baum:2023cct,Fung:2025cub,Wang:2026fmv}.

To account for the finite spatial resolution of the readout technique, we assume a Gaussian response for the measured track length, with a standard deviation $\sigma_x$. The expected number of events in the $n$-th analysis bin is given by
\begin{equation}
    N_n
    =
    \int_0^\infty dx\,
    W(x;x_n^\text{L},x_n^\text{U})
    \frac{dR}{dx},
    \label{eq:observed_track_counts}
\end{equation}
where $x_n^\text{L}$ and $x_n^\text{U}$ denote the lower
and upper boundaries of the analysis bin, respectively.
The window function
\begin{equation}
    W(x;x_n^\text{L},x_n^\text{U})
    =
    \frac{1}{2}
    \left[\mathrm{erf}
        \left(
            \frac{x-x_n^\text{L}}{\sqrt{2}\sigma_x}
        \right)
        -
        \mathrm{erf}
        \left(
            \frac{x-x_n^\text{U}}{\sqrt{2}\sigma_x}
        \right)
    \right],
    \label{eq:window_function}
\end{equation}
represents the probability that a track with true
length $x$ is reconstructed within the $n$-th analysis bin. For the SAXS readout scenario considered here,
we take $\sigma_x=15\,\mathrm{nm}$.

We now turn to the relevant backgrounds for
paleodetector searches. Following previous
studies~\cite{Drukier:2018pdy,Baum:2021jak},
we neglect tracks induced by electronic recoils and light ions with nuclear charge $Z\leq2$, which are assumed not to produce observable persistent damage tracks in the target mineral.
Naturally occurring crystal defects, such as point defects, dislocations, and cracks, can in principle be distinguished from nuclear-recoil tracks through their characteristic morphologies and length scales. Cosmic-ray-induced backgrounds are assumed to be negligible for mineral samples obtained from sufficiently large depths. In addition, spontaneous-fission tracks typically have lengths of $\mathcal{O}(10$--$20)\,\mu\mathrm{m}$ and can largely be excluded by restricting the analysis to shorter tracks.

We therefore consider the following three dominant background components:
\begin{itemize}
    \item Nuclear recoils induced by solar, atmospheric, and supernova neutrinos~\cite{OHare:2020lva,Baum:2019fqm};

    \item Nuclear recoils induced by radiogenic neutrons,
    which are produced through the spontaneous fission
    of heavy isotopes and $(\alpha,n)$ reactions;

    \item The recoiling $^{234}\mathrm{Th}$ nuclei
    produced in the first $\alpha$ decay of the
    $^{238}\mathrm{U}$ decay chain,
    $^{238}\mathrm{U}\rightarrow{}^{234}\mathrm{Th} +\alpha$~\cite{Baum:2018tfw,Drukier:2018pdy,Baum:2019fqm,Baum:2021chx}.
\end{itemize}
The corresponding background recoil spectra are calculated using the \texttt{paleoSpec}
package~\cite{Baum:2018tfw,Drukier:2018pdy,Baum:2019fqm,Baum:2021chx} and converted into track-length spectra using the same response treatment as adopted for the BBDM signal. This ensures a consistent treatment of the signal
and background contributions in the subsequent
sensitivity analysis.

\subsection{Track-length spectra and electronic stopping}
\label{subsec:electronic_stopping}

At sufficiently high recoil energies, ES can become the dominant energy-loss
mechanism for recoiling nuclei. Unlike nuclear stopping, which transfers energy to lattice atoms and can produce atomic displacements,
ES primarily transfers energy to the electronic
degrees of freedom of the target material. Consequently, the total propagation distance of
an energetic recoil nucleus does not necessarily
correspond to the length of a persistent,
experimentally observable damage track~\cite{Fung:2025cub}. The microscopic relation between these energy-loss
mechanisms and persistent track formation, however, remains incompletely understood.

To assess the potential impact of ES on the
predicted track-length spectra, we adopt a
conservative phenomenological prescription in
which only portions of a recoil trajectory where
nuclear stopping exceeds ES are assumed to
contribute to the observable damage track.
This prescription is intended to estimate the
potential reduction in observable track lengths
associated with the dominance of ES at high
recoil energies, rather than to provide a
microscopic description of track formation.
In the following, we compare three different
treatments of recoil-track formation:
the conventional SP approximation,
the MC-based treatment described in Sec.~\ref{subsec:track_conversion},
and the MC-based treatment incorporating the
additional ES correction, hereafter referred
to as MC+ES.

\begin{figure*}[t]
\centering
\begin{minipage}[t]{0.48\textwidth}
    \centering
    \includegraphics[width=\linewidth]{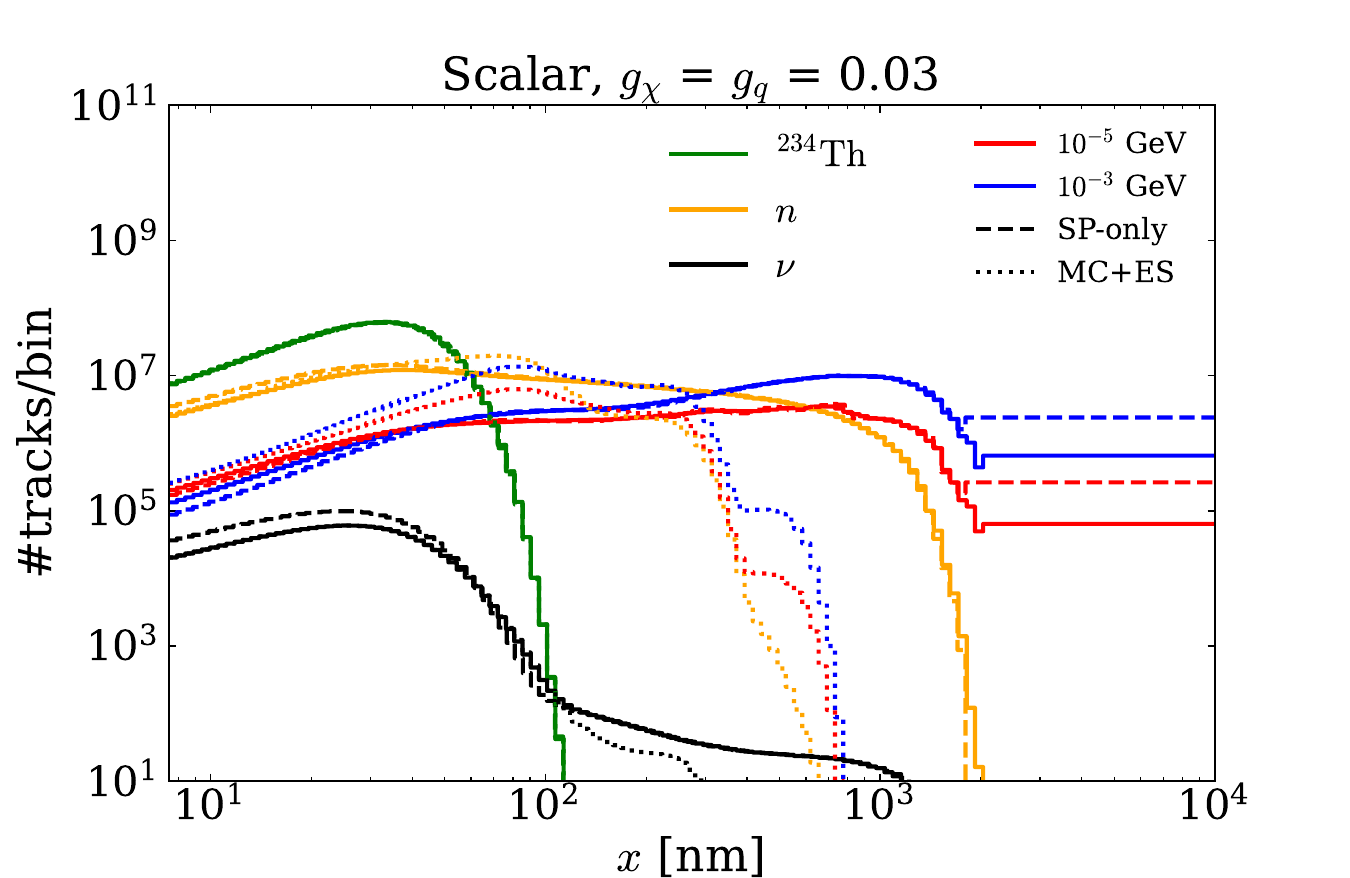}
\end{minipage}
\hfill
\begin{minipage}[t]{0.48\textwidth}
    \centering
    \includegraphics[width=\linewidth]{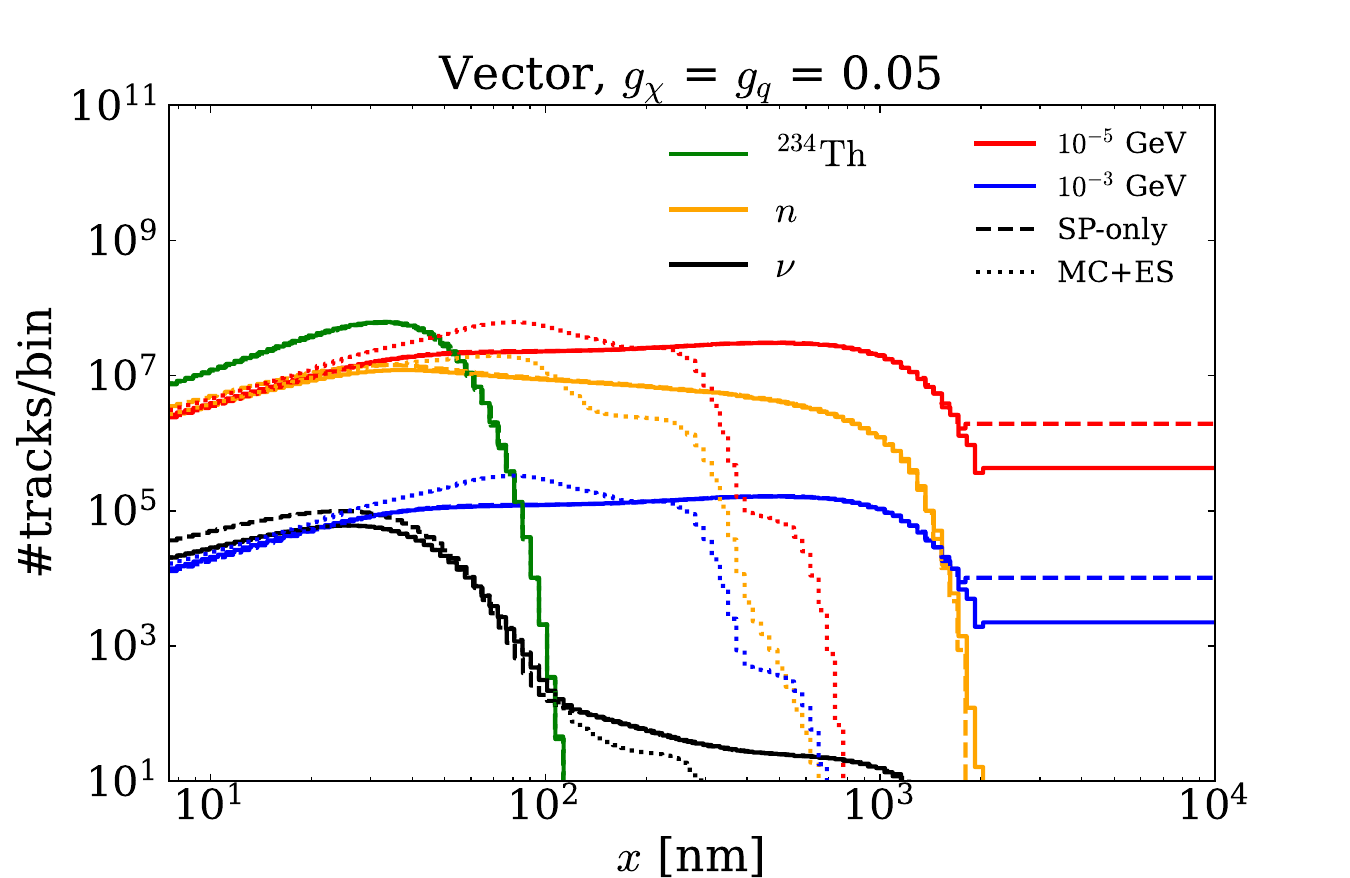}
\end{minipage}

\vspace{0.3cm}

\begin{minipage}[t]{0.48\textwidth}
    \centering
    \includegraphics[width=\linewidth]{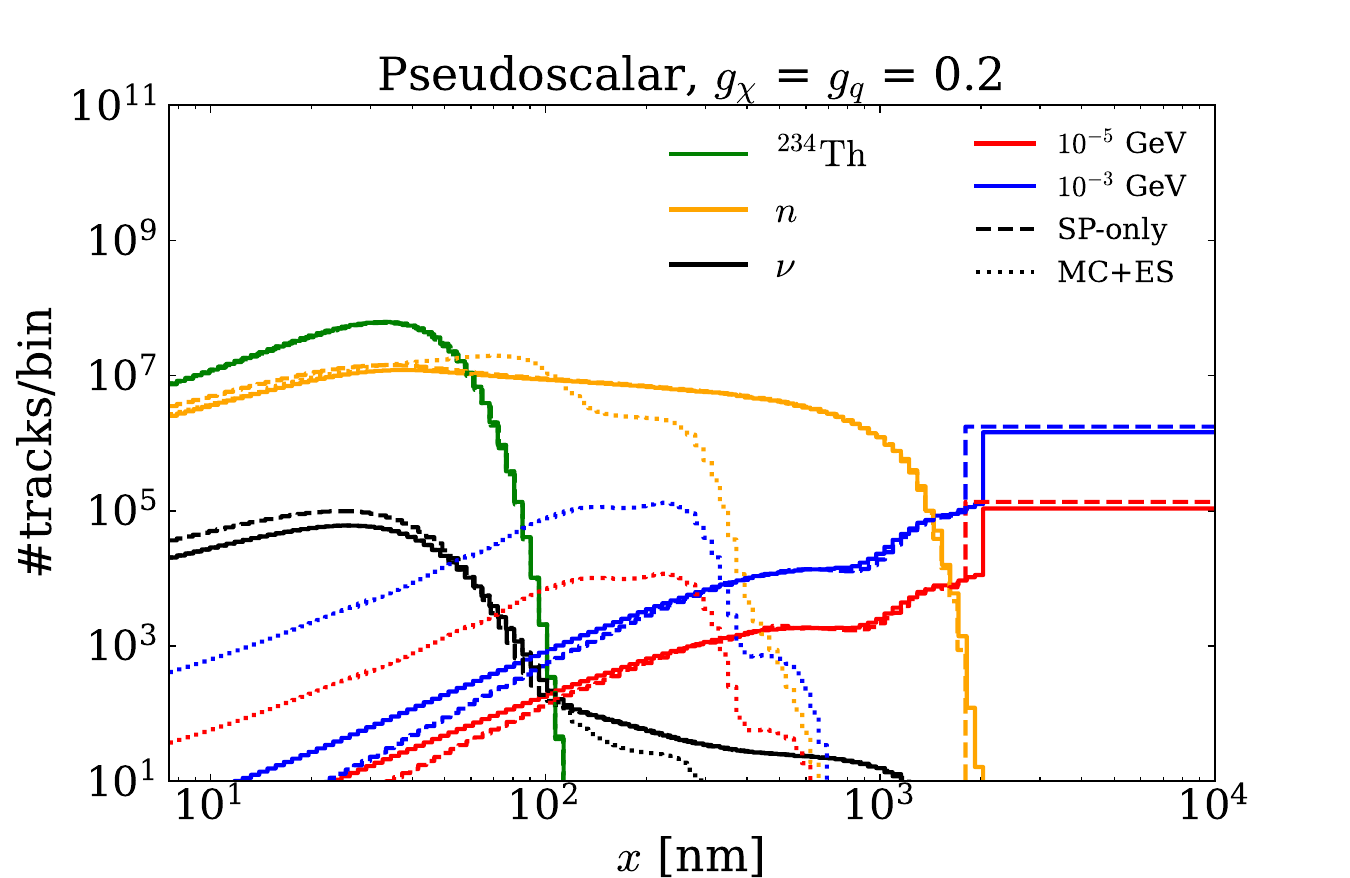}
\end{minipage}
\hfill
\begin{minipage}[t]{0.48\textwidth}
    \centering
    \includegraphics[width=\linewidth]{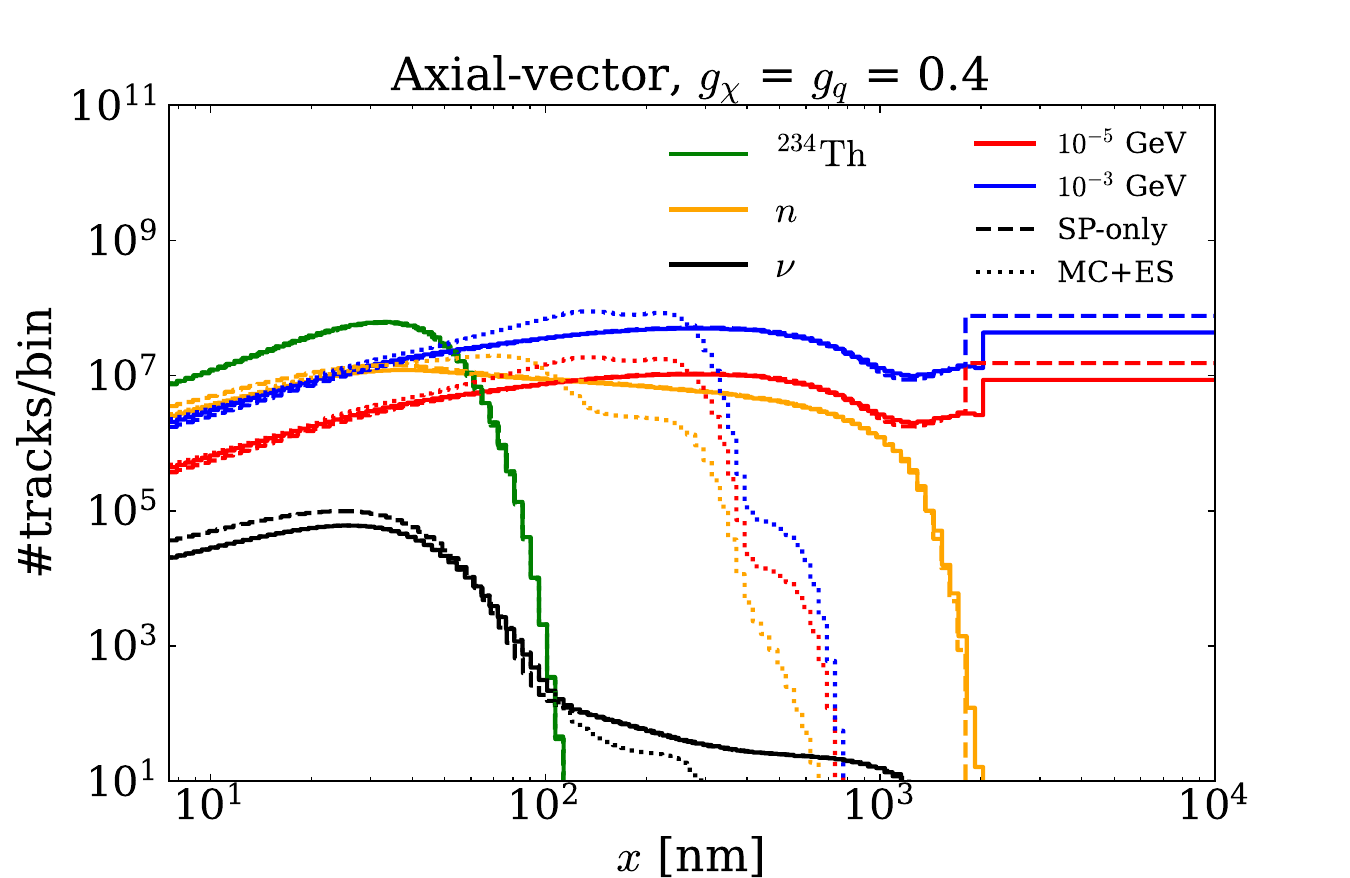}
\end{minipage}
\caption{Binned track-length spectra in olivine for the BBDM signal from BL~Lacertae and the relevant background components, shown for the four interaction models considered in this work. The red and blue curves correspond to $m_\chi=10^{-5}$ and $10^{-3}~\mathrm{GeV}$, respectively. The solid, dashed, and dotted curves represent
the MC, SP-only, and MC+ES treatments,
respectively. The backgrounds from $^{234}{\rm Th}$ recoils, radiogenic neutrons, and neutrinos are shown in green, orange, and black, respectively. The mediator mass is fixed at
$m_{\rm med}=0.3~{\rm GeV}$, with the benchmark coupling constants indicated in each panel.}
\label{fig:Bin_counts}
\end{figure*}

Figure~\ref{fig:Bin_counts} shows the
resulting binned track-length spectra of the BBDM
signal from BL~Lacertae, together with the relevant background components, for the four interaction models considered in this work. For each interaction model, we consider two
benchmark DM masses, $m_\chi=10^{-5}$ and
$10^{-3}~{\rm GeV}$, represented by the red
and blue curves, respectively.
The mediator mass is fixed at
$m_{\rm med}=0.3~{\rm GeV}$, with the benchmark
couplings indicated in each panel. The backgrounds associated with $^{234}{\rm Th}$
recoils, radiogenic neutrons, and neutrinos are
shown in green, orange, and black, respectively.
The solid, dashed, and dotted curves correspond
to the MC, SP-only, and MC+ES treatments,
respectively.

The track-length spectra obtained using the
MC-based treatment are generally in good agreement with those derived from the conventional SP approximation. Nevertheless, fluctuations in the track-formation
process broaden the resulting distributions,
allowing a fraction of background events to
populate larger track lengths than predicted
by the deterministic approximation.
Although these differences are relatively modest
over much of the track-length range, they can
become important in the long-track region,
where the expected background event counts
are small.

In the absence of the additional ES correction,
BBDM-induced nuclear recoils can produce tracks
extending beyond $\mathcal{O}(2000)~{\rm nm}$,
where all the relevant background components
rapidly decrease.
This feature is particularly advantageous for
BBDM searches with paleodetectors, as it provides
access to a region of the track-length spectrum
with strongly suppressed backgrounds. To exploit this feature, we introduce the final long-track bin.
The upper boundary of this bin is fixed at
$10~\mu{\rm m}$, while its lower boundary is
determined by requiring the expected number of
radiogenic-neutron events within the bin to
be smaller than $0.5$.
This nearly background-free bin is expected to
provide substantial discriminating power in the
search for BBDM.

Once the additional ES correction is included,
however, the contribution of energetic nuclear
recoils to the long-track region is suppressed,
as illustrated by the dotted curves in Figure \ref{fig:Bin_counts}. The BBDM-induced track-length spectra are
consequently shifted toward shorter track lengths, where the background contributions become more significant. This reduction in the number of signal events in the low-background region is expected to weaken the sensitivity of paleodetectors to BBDM.
The impact of ES is particularly pronounced for
pseudoscalar-mediated interactions.
Owing to the strong momentum suppression of
pseudoscalar scattering at small momentum
transfers, energetic nuclear recoils contribute
more substantially to the resulting signal
than in interaction scenarios without such
a suppression.
The corresponding track-length spectrum is
therefore especially sensitive to the treatment
of energy loss and track formation at high
recoil energies.

These results demonstrate that the ability of
energetic BBDM particles to produce long recoil
tracks constitutes a key advantage of
paleodetectors over conventional direct-detection
experiments.
At the same time, they highlight the importance
of reliably modeling persistent damage-track
formation at high recoil energies when assessing
the sensitivity of paleodetectors to BBDM.

\section{Projected Sensitivities and Discussion}
\label{sec:paleo_cons}
Having obtained the BBDM-induced track-length spectra and
the relevant backgrounds in the previous section, we now
assess the sensitivity of paleodetectors to DM--proton
interactions. For comparison, we also derive the corresponding
BBDM constraints using publicly available data from
the PandaX-4T experiment.

To facilitate comparisons among different interaction
models and with existing experimental constraints,
we present our results in terms of the DM mass and
the reference DM--proton scattering cross section.
For the scalar and vector interactions, the SI
cross sections at zero momentum transfer are given by
\begin{equation}
\sigma_{\chi p}^S = \frac{g_{S \chi}^2 g_{Sp}^2}{\pi m_\phi^4}\,\mu_{\chi p}^2,
\label{eq:scalar}
\end{equation}
\begin{equation}
\sigma_{\chi p}^V = \frac{g_{V \chi}^2 g_{Vp}^2}{\pi m_V^4}\,\mu_{\chi p}^2.
\end{equation}
For the pseudoscalar and axial-vector interactions,
we define
\begin{equation}
\sigma_{\chi p}^{P,\text{ref}} = \frac{g_{P \chi}^2 g_{Pp}^2}{\pi m_a^4}\,\mu_{\chi p}^2,
\end{equation}
\begin{equation}
\sigma_{\chi p}^A = 3\frac{g_{A \chi}^2 g_{Ap}^2}{\pi m_A^4}\,\mu_{\chi p}^2,
\label{eq:axialvector}
\end{equation}
where $\mu_{\chi p}=m_\chi m_p/(m_\chi+m_p)$ is the
DM--proton reduced mass. Note that
$\sigma_{\chi p}^{P,\mathrm{ref}}$ serves only as a
reference normalization rather than a physical
zero-momentum-transfer cross section, since
pseudoscalar-mediated scattering vanishes as $Q^4$ in
the limit $Q\to0$. In the following, the sensitivities
and constraints are presented in the
$m_\chi$--$\sigma_{\chi p}$ plane for each interaction
model.
\begin{figure*}[p]
    \centering

    \includegraphics[
    width=0.48\textwidth,
    height=0.22\textheight,
    keepaspectratio]
    {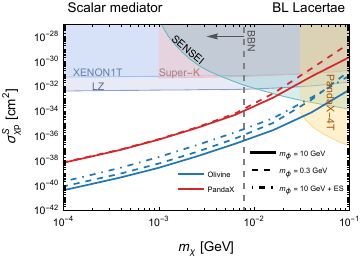}
    \hspace{0mm}
    \includegraphics[
    width=0.48\textwidth,
    height=0.22\textheight,
    keepaspectratio]
    {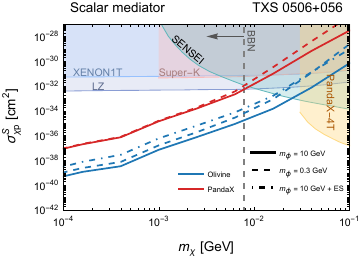}

    \vspace{1mm}

    \includegraphics[
    width=0.48\textwidth,
    height=0.22\textheight,
    keepaspectratio]
    {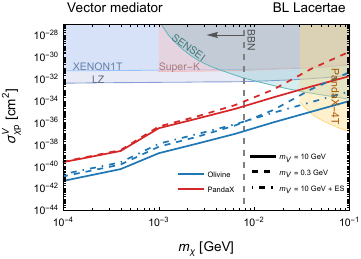}
    \hspace{0mm}
    \includegraphics[
    width=0.48\textwidth,
    height=0.22\textheight,
    keepaspectratio
]{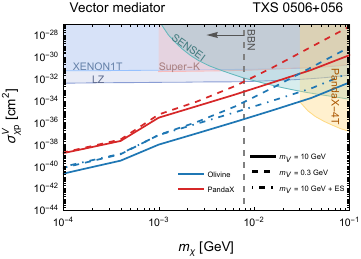}

    \vspace{1mm}

    \includegraphics[
    width=0.48\textwidth,
    height=0.22\textheight,
    keepaspectratio
]{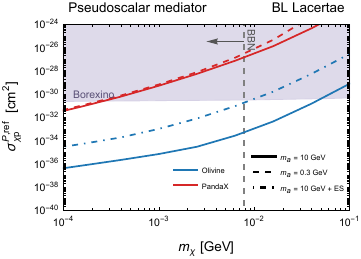}
    \hspace{0mm}
    \includegraphics[
    width=0.48\textwidth,
    height=0.22\textheight,
    keepaspectratio
]{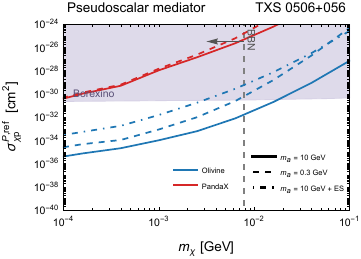}

    \vspace{1mm}

   \includegraphics[
    width=0.48\textwidth,
    height=0.22\textheight,
    keepaspectratio
]{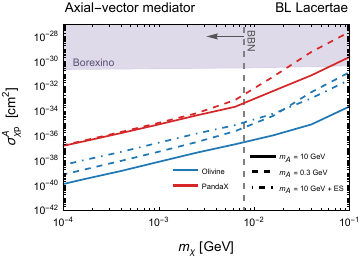}
    \hspace{0mm}
   \includegraphics[
    width=0.48\textwidth,
    height=0.22\textheight,
    keepaspectratio
]{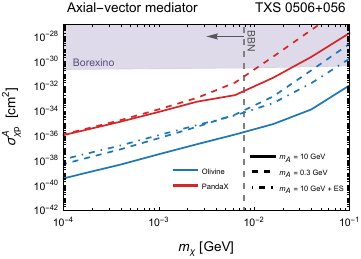}

   \caption{Projected sensitivities of an olivine paleodetector to
BBDM from BL Lacertae (left column) and TXS~0506+056
(right column), together with the corresponding
constraints derived from PandaX-4T data. The blue and red curves represent the paleodetector
sensitivities obtained using the MC treatment and the
PandaX-4T constraints, respectively.
The solid and dashed curves correspond to
$m_{\rm med}=10$ and $0.3~\mathrm{GeV}$,
respectively.
The blue dash-dotted curves show the paleodetector
sensitivities obtained using the MC+ES treatment
for $m_{\rm med}=10~\mathrm{GeV}$.
Existing CRDM constraints from XENON1T \cite{Bringmann:2018cvk}, Super-K \cite{Super-Kamiokande:2022ncz}, LZ \cite{LZ:2025iaw}, and Borexino \cite{Borexino:2013bot} together with complementary constraints from PandaX-4T~\cite{PandaX:2023xgl}, SENSEI~\cite{SENSEI:2023zdf}, and BBN~\cite{Giovanetti:2021izc} are also shown for comparison.}
    \label{fig:BBDM_constraints}
\end{figure*}

To estimate the projected sensitivity of paleodetectors,
we perform a binned spectral analysis of the predicted
track-length distributions using the \texttt{paleoSens}
package \cite{Baum:2018tfw,Drukier:2018pdy,Baum:2019fqm,Baum:2021chx}.
For a given DM mass and interaction cross section,
the expected number of events in each track-length
bin is obtained by summing the BBDM signal and the
background contributions discussed in Sec.~IV.
Following the statistical framework developed in
Ref.~\cite{Baum:2021jak},
the likelihood is constructed assuming Poisson
statistics for the event counts in individual bins.
A profile-likelihood analysis is then employed to
derive the projected upper limits on the DM--proton
cross section at the 90\% confidence level (C.L.).

For comparison, we derive BBDM constraints using the  publicly available data from PandaX-4T, with a combined
exposure of $1.54~\mathrm{t\,yr}$ \cite{PandaX:2024qfu}.
We use the event counts reported in Table~I
of Ref.~\cite{PandaX:2024qfu}, which comprise a total of 2490 observed events and a nominal background expectation of 2439 events.
Assuming Poisson statistics for the total event count and fixing the background expectation to its nominal value, we obtain a 90\% C.L. upper limit on the number
of BBDM-induced events of $N_{\rm lim}=116.17$.

The combined PandaX-4T exposure consists of two data-taking 
periods, Run0 and Run1, with exposures of 
$\epsilon_0 = 0.54~\mathrm{t\,yr}$ and 
$\epsilon_1 = 1.00~\mathrm{t\,yr}$, respectively. 
The corresponding nuclear recoil energy windows are 
$[T_0^{\min}, T_0^{\max}] = [4,94]~\mathrm{keV}$ and 
$[T_1^{\min}, T_1^{\max}] = [3,103]~\mathrm{keV}$.
For a given interaction model, the differential 
BBDM-induced scattering rate per target nucleus of 
isotope $i$ is given by
\begin{equation}
    \frac{d\Gamma_i}{dT_i}
    =
    \int_{T_\chi^{\min}(T_i)}^{\infty}
    dT_\chi\,
    \frac{d\sigma_{\chi i}^{\rm EL}}{dT_i}
    \frac{d\Phi_\chi}{dT_\chi},
    \label{eq:BBDM_Xe_rate}
\end{equation}
where the differential scattering cross sections for 
the four interaction models considered in this work 
are given in Eqs.~\eqref{eq:dsigma_dTi_S}--\eqref{eq:dsigma_dTi_A}.

While all xenon isotopes contribute to SI scattering  mediated by scalar and vector mediators, only isotopes with nonzero nuclear spin contribute to SD scattering 
mediated by pseudoscalar and axial-vector mediators  within the nuclear-response approximation adopted here. 
For natural xenon, the two relevant isotopes are 
$^{129}\mathrm{Xe}$ and $^{131}\mathrm{Xe}$, with  isotopic abundances of $0.26401$ and $0.21232$ and  nuclear spins of $J=1/2$ and $3/2$, respectively. 
The corresponding proton and neutron spin expectation  values are 
$(\langle S_p\rangle,\langle S_n\rangle)
=(0.010,0.329)$ for $^{129}\mathrm{Xe}$ and 
$(-0.009,-0.272)$ for $^{131}\mathrm{Xe}$~\cite{Menendez:2012tm}.

Assuming unit detection efficiency within each recoil energy window, the total number of BBDM-induced recoil  events is given by
\begin{equation}
    N_{\rm BBDM}
    =
    \sum_{k=0,1}
    \frac{\epsilon_k}{\overline{m}_{\rm Xe}}
    \sum_i \eta_i
    \int_{T_k^{\min}}^{T_k^{\max}}
    dT_i\,\frac{d\Gamma_i}{dT_i},
    \label{eq:BBDM_Xe_events}
\end{equation}
where $\eta_i$ denotes the natural isotopic abundance 
of isotope $i$, and $\overline{m}_{\rm Xe}$ is the  abundance-weighted average nuclear mass of natural xenon.

The upper limits on the DM--proton scattering cross 
section for the four interaction models are then 
derived by requiring $N_{\rm BBDM}\leq N_{\rm lim}$. 
The same PandaX-4T data set and statistical procedure 
are employed for all four interaction models, with 
the predicted signal rates accounting for their 
distinct scattering cross sections and nuclear 
responses. We emphasize that this simplified counting  analysis provides an approximate recast of the  PandaX-4T data rather than a dedicated experimental search for BBDM.

Figure~\ref{fig:BBDM_constraints} summarizes the resulting limits on $\sigma_{\chi p}$ of the four interaction models for BL Lacertae (left column) and TXS~0506+056 (right column). The blue lines represent the projected sensitivities of an olivine paleodetector and the red lines represent constraints derived from PandaX-4T data.
For each interaction model, we consider two
benchmark mediator masses,
$m_{\rm med}=10~{\rm GeV}$ (solid curves)
and $0.3~{\rm GeV}$ (dashed curves). Existing CRDM constraints from XENON1T \cite{Bringmann:2018cvk}, Super-K \cite{Super-Kamiokande:2022ncz}, LZ \cite{LZ:2025iaw}, and Borexino \cite{Borexino:2013bot} together with complementary constraints from PandaX-4T~\cite{PandaX:2023xgl}, SENSEI~\cite{SENSEI:2023zdf}, and big bang
nucleosynthesis (BBN)~\cite{Giovanetti:2021izc} are also shown for comparison.

A notable feature of Fig.~\ref{fig:BBDM_constraints} is
that paleodetectors give stronger constraints on DM--proton cross sections than PandaX-4T over a broad range of sub-GeV DM masses, and the improvement can reach one to five orders of magnitude, depending on the DM mass, mediator mass, and interaction model.
The improvement comes from the large exposures achievable with paleodetectors and the access to long recoil tracks, where the dominant backgrounds are strongly suppressed.

Another feature is that the projected sensitivities also depend strongly on the
mediator mass. Although a lighter mediator enhances scattering for fixed coupling constants, the situation is different when the results are expressed in terms of the reference DM--proton cross section. For a fixed
DM mass and reference cross section, the product of the squared mediator couplings scales as
$g_{i\chi}^2g_{ip}^2\propto m_{\rm med}^4$ (see Eqs.~\eqref{eq:scalar}--\eqref{eq:axialvector}).
Consequently, the propagator dependence of the
scattering cross section can be expressed in terms of the suppression factor $\left(m_{\rm med}^2/(Q^2+m_{\rm med}^2)\right)^2$. 
A lighter mediator therefore generally leads to a
stronger suppression of scattering at finite momentum
transfers for a fixed reference cross section.

To quantify the impact of ES on the
projected sensitivities, we also present the results obtained using the MC+ES treatment for
$m_{\rm med}=10~\mathrm{GeV}$, shown as the blue
dash-dotted curves in Fig.~\ref{fig:BBDM_constraints}.
The corresponding results for $m_{\rm med}=0.3~\mathrm{GeV}$
are not shown, since the impact of ES
is less significant for this benchmark.
Consistent with the track-length spectra
discussed in Sec.~\ref{sec:BBDMtrack}, the additional ES correction weakens the projected sensitivities by reducing the signal contribution in the long-track region, where the background event counts are small. This effect is particularly pronounced for the pseudoscalar and axial-vector interactions.
For the pseudoscalar interaction, the strong
suppression of scattering at small momentum
transfers favors energetic nuclear recoils,
whose contribution to the observable
track-length spectrum is especially sensitive
to the treatment of ES.
These results highlight the importance of
accurately modeling persistent damage-track
formation at high recoil energies when
assessing the sensitivity of paleodetectors
to relativistic DM.


\section{Conclusion}
\label{sec:conclusion}
In this work, we have performed a systematic study of BBDM detection with paleodetectors
for four representative DM--quark interactions mediated
by scalar, vector, pseudoscalar, and axial-vector
particles.
Taking BL Lacertae and TXS~0506+056 as representative
sources, we calculate the BBDM fluxes including
both elastic scattering and DIS, and investigate
the potential impact of DM annihilation on the
density spikes surrounding the central SMBHs.
Using olivine as the target material, we employ
MC simulations with \texttt{TRIM} to obtain
the track-length distributions of recoiling nuclei
and construct the corresponding BBDM-induced
track-length spectra.

Owing to their high kinetic energies, BBDM particles can induce energetic nuclear recoils that produce long damage tracks extending into regions where the dominant backgrounds are strongly suppressed.
This feature, together with the exceptionally large exposures achievable over geological timescales, makes paleodetectors particularly well suited to probing light DM.
For a benchmark exposure of $100~{\rm g\,Gyr}$
and a spatial resolution of $15~{\rm nm}$,
we find that the projected sensitivities obtained
using the MC treatment can improve upon the
corresponding BBDM constraints derived from
PandaX-4T data by approximately one to five
orders of magnitude, depending on the DM mass,
mediator mass, and underlying interaction.

We further investigate the impact of ES on the
predicted track-length spectra and the resulting
sensitivities.
The additional ES correction suppresses the
contribution of energetic nuclear recoils to
the long-track region, thereby weakening the
projected sensitivities, particularly for
pseudoscalar and axial-vector interactions.
These findings highlight the importance of
accurately modeling persistent damage-track
formation at high recoil energies.
Although the projected sensitivities are subject
to uncertainties in the astrophysical properties
of BBDM sources and the response of the target
mineral, our results demonstrate the considerable
potential of paleodetectors as a complementary
probe of light DM accelerated by astrophysical
sources.


\section{Acknowledgments}
\label{sec:acknow}
The work of  J.-W.W. was supported by the National Natural Science Foundation of China (NSFC) under Grants
No. 12405119, the Natural Science Foundation of Sichuan Province under Grant No. 2025ZNSFSC0880, and Fundamental Research Funds for the Central Universities (Grant No. Y030242063002070). This work was also supported by the State Key Laboratory of Dark Matter Physics.

\newpage
\bibliography{paleoDM}

\end{document}